\documentclass[prd,
,superscriptaddress,
nofootinbib,
tightenlines ]{revtex4}
\usepackage{epsfig}
\usepackage[colorlinks=true,linkcolor=blue,urlcolor=blue,citecolor=blue]{hyperref}

\usepackage{amsfonts}
\usepackage{amssymb}
\usepackage{amsmath}
\usepackage{slashed}

\newcommand{\ben}{\begin{displaymath}}
\newcommand{\een}{\end{displaymath}}
\newcommand{\be}{\begin{equation}}
\newcommand{\ee}{\end{equation}}
\newcommand{\bea}{\begin{eqnarray}}
\newcommand{\eea}{\end{eqnarray}}

\newcommand{\vs}{v_s}
\newcommand{\ve}{v_e}

\providecommand{\Mbh}{M_\bullet}
\providecommand{\xc}{x} 
\providecommand{\gppn}{\gamma_{\rm PPN}}
\providecommand{\bppn}{\beta_{\rm PPN}}
\providecommand{\Ladv}{L_{\rm adv}}
\providecommand{\Lshd}{L_{\rm sh}} 
\providecommand{\mv}{\boldsymbol m}
\providecommand{\Kk}{\mathcal K}
\providecommand{\EE}{\mathbb E}
\providecommand{\wdr}[1]{\hat w_{#1}}
\providecommand{\Ltot}{L_{\rm tot}}
\providecommand{\vphi}{\boldsymbol\phi}
\providecommand{\wcl}[1]{w_{#1}}
\providecommand{\rh}{r_h}
\providecommand{\At}{\tilde A}
\newcommand{\at}[1]{\big|_{#1}}
\providecommand{\Bt}{\tilde B}
\providecommand{\Wt}{\tilde W}
\providecommand{\Kt}{\tilde K}
\usepackage[toc,page]{appendix}
\usepackage[ngerman, english]{babel}
\usepackage{pstricks}
\usepackage{color}
\usepackage{float}
\usepackage{mwe}
\usepackage{enumitem}
\usepackage{cancel}

\usepackage{pdfpages}
\usepackage{hyperref}
\graphicspath{ {./images/} }

\begin{document}

\title
{
A Bayesian test of the Kerr metric of Sgr~A* with a Gaussian-process prior over black-hole metrics
}

\author{Herzallah Alharazin}
\author{Julia Yu.~Panteleeva}
\affiliation{Institut f\"ur Theoretische Physik II, Ruhr-Universit\"at Bochum, D-44780 Bochum, Germany}

\date{\today}

\begin{abstract}
We test whether the metric of the black hole Sgr~A* is the Kerr metric without restricting the alternatives to a single class or parametrisation.
The prior over metrics gives equal probability to the Kerr metric and to a Gaussian process centred on it, whose kernel is built from eight classes of non-Kerr black holes.
Draws of this prior are weighted with the likelihood of two data:~the advance of the pericentre of the stars that orbit Sgr~A*, and the size of its shadow.
The data raise the probability of Kerr from $0.50$ to $0.64$, an evidence ratio of $1.8$ ($1.3$ to $3.3$ for variants of the prior), and show no large deviation from Kerr; they cannot yet distinguish it from a black hole with a moderate charge or a regular core, but errors four times smaller would.
If the metric is not Kerr, the data constrain $g_{tt}$ at all radii but $g_{rr}$ only near the black hole, and they bound quantities that neither datum measures:~with probability $0.95$ the areal radius of the horizon is below $2.2\,\Mbh$ and the period of the innermost stable circular orbit below $32$~min, so that the hot spots seen in the flares of Sgr~A* orbit outside it.
These bounds hardly depend on the width of the prior; the quadrupole and $\gppn$, in contrast, appear constrained only when the alternatives are restricted to the named classes, which fix them.
\end{abstract}

\maketitle

\section{Introduction}
\label{sec:intro}
In general relativity a stationary black hole in vacuum is a Kerr black hole~\cite{Kerr:1963ud}:~its metric is fixed by a mass and a spin~\cite{Israel:1967wq,Carter:1971zc,Robinson:1975bv}.
Whether the black holes in the sky are of this kind is a question for observation:~a deviation could signal matter or fields around the black hole, or a theory of gravity other than general relativity~\cite{Cardoso:2019rvt}.
With gravitational waves, the ringdown of GW250114 agrees with the spectrum of a Kerr black hole to $30\,\%$~\cite{LIGOScientific:2025rid}.

For a supermassive black hole the best data are those of Sgr~A*, the compact object of about four million solar masses at the centre of our Galaxy~\cite{GRAVITY:2021xju}.
Two kinds of data probe its gravitational field, at very different distances from it.
The first are the positions and the redshifts of the stars that orbit it, monitored since 1992~\cite{Ghez:2008ms,Boehle:2016imz,Gillessen:2017jxc,Chu:2017gvt,Do:2019txf}.
The star S2 passes the black hole every 16 years at about 1400 Schwarzschild radii, and both its gravitational redshift~\cite{GRAVITY:2018ofz,Do:2019txf} and the advance of its pericentre~\cite{GRAVITY:2020gka,GRAVITY:2024tth} have been measured.
The second is the size of the shadow, obtained from the image of the Event Horizon Telescope~\cite{EventHorizonTelescope:2022wkp}; it is set by the light that circles the black hole, at about 1.5 Schwarzschild radii, and lies within about $10\,\%$ of the Kerr prediction~\cite{EventHorizonTelescope:2022xqj}.

These data have been compared with alternatives to Kerr in two ways.
The first takes a known solution with one more parameter, such as a charge or the size of a regular core, and bounds this parameter with the shadow~\cite{EventHorizonTelescope:2022xqj,EventHorizonTelescope:2021dqv,Vagnozzi:2022moj} or with the orbits of the stars~\cite{deLaurentis:2022oqa}; comparisons of several such static solutions with the orbit of S2~\cite{Navarrete:2026zyu,Bambhaniya:2026slo}, in Ref.~\cite{Bambhaniya:2026slo} also with the size of the shadow, find no significant preference among them.
The second deforms the Kerr metric by parametric functions~\cite{Johannsen:2011dh,Johannsen:2013szh,Rezzolla:2014mua,Konoplya:2016jvv} and bounds their leading coefficients~\cite{EventHorizonTelescope:2020qrl,EventHorizonTelescope:2022xqj}; for the orbits of the stars these are the post-Newtonian parameters~\cite{Losada:2024wdd}.
Both ask how large a deviation of a chosen form may be, and which of the chosen forms the data prefer.
Other analyses fix no form of the metric and ask what a single measurement constrains locally:~the size of the shadow fixes one property of $g_{tt}$ where light circles the black hole, whatever the metric is elsewhere~\cite{Broderick:2023jfl}, and future images~\cite{Lara:2021zth} and the ringdown~\cite{DeSimone:2026jqv} constrain the metric near the same radius; there, a prior on the global form of the metric is found to shape what is inferred locally~\cite{DeSimone:2026jqv}.
The stars and the shadow constrain one metric only through what is assumed about it between their radii.

Here the assumption is a prior over metrics at all radii outside the horizon, which is not confined to named classes and whose influence on the result we vary.
We build it in analogy with the equation of state of neutron stars, where a Gaussian process conditioned on candidate models replaces a parametrisation~\cite{Landry:2018prl,Essick:2019ldf} and conclusions are quoted with their dependence on the prior~\cite{Annala:2023cwx}; Gaussian processes also describe deviations from general relativity in gravitational waveforms~\cite{Pacilio:2025wel}.
We consider stationary, axisymmetric and asymptotically flat black holes, that is, objects with a horizon, and describe each by five constants and six functions of the radius~\cite{Konoplya:2016jvv}.
The prior gives equal probability to two parts:~the Kerr metric and a Gaussian process centred on Kerr, whose kernel is computed from eight classes of non-Kerr black holes, among them charged, regular and parametrically deformed ones.
The process has the covariance of these classes:~its draws deviate from Kerr by amounts of the same size, with the same correlations between radii and between the components of the metric.~A draw, however, combines the deviations of all eight classes, and is in general a member of none of them.~The construction follows our denoising diffusion models for the gravitational form factors of the proton~\cite{Alharazin:2026wfh} and the equation of state of neutron stars~\cite{Panteleeva:2026zxs}, whose prior is learned from ten classes of functional forms.~Their most powerful feature is inpainting:~known values of the function, from lattice QCD or chiral effective field theory, are imposed during the sampling.~For the metric of Sgr~A* there are no such data:~neither the advance of the pericentre nor the size of the shadow fixes a value of the metric at a given radius.~Both therefore enter through a weighting of the draws, as the astrophysical data do in Ref.~\cite{Panteleeva:2026zxs}, and we replace the diffusion model by its Gaussian limit, a normal distribution with the covariance of the training set, which a diffusion model with a linear denoiser samples and trained ones approach when they generalize~\cite{Wang:2024,Li:2024}.~For every draw we compute the advance of the pericentre of a star and the size of the shadow, and weight the draw with the likelihood of the measured values.
The weighted draws are the posterior of the metric, and the total weight of the Kerr draws is the probability that the metric is Kerr.

Section~\ref{sec:prior} defines the nine classes and the representation common to them, and Sec.~\ref{sec:mkgp} constructs the Gaussian process from the classes.~Section~\ref{sec:reweight} gives the likelihoods of the advance of the pericentre and of the size of the shadow, and explains why the redshifts of the stars are not among the data.~Section~\ref{sec:results} presents the posterior, Sec.~\ref{sec:prior-dep} its dependence on the prior, Sec.~\ref{sec:sensitivity} what the present and future data can distinguish, and Sec.~\ref{sec:conclusion} our conclusions.~The appendices give the far field of a draw and the advance of the pericentre (Appendix~\ref{ap:advance}) and the computation of the shadow (Appendix~\ref{ap:shadow}).

\section{Prior}
\label{sec:prior}
The prior over metrics has two parts, which are assembled from $N_{\rm c}=9$ classes.
A class is a set of stationary, axisymmetric, asymptotically flat black-hole metrics, given by a line element with free parameters, together with a probability law on the admissible range of these parameters.
Throughout, $G=c=1$, $\Mbh$ is the mass of the black hole, $r_h$ the radius of its event horizon, $J$ its angular momentum and $a \equiv J/\Mbh$ its spin parameter.
Of the nine classes, one consists of the Kerr metrics and eight are non-Kerr.
The prior is
\be
P_0 = p\, \mathcal C_1 + (1-p)\, P_{\rm MK}\,, \qquad p = \tfrac12\,,
\label{eq:prior-mix}
\ee
where $\mathcal C_1$ is the law of class 1, the Kerr metrics, $P_{\rm MK}$ is the Gaussian process assembled from the eight non-Kerr classes (Sec.~\ref{sec:mkgp}), and $p$ is the prior probability that the metric is Kerr, chosen so that neither hypothesis dominates the prior.

All classes are written in coordinates $(t,r,\theta,\varphi)$ of Boyer--Lindquist type~\cite{Boyer:1966qh} (the radial coordinate is called $\rho$ in class 7), in which the metric does not depend on $t$ and $\varphi$ and is invariant under the simultaneous reflection $t\to-t$, $\varphi\to-\varphi$.
We require every member of a class to be a black-hole metric on the whole exterior, from the event horizon to infinity:~(i)~the horizon is regular; for metrics with this reflection symmetry it is then a Killing horizon whose angular velocity $\Omega_{\rm H}$ and surface gravity $\kappa_{\rm H}$ are constant over it, whatever the field equations~\cite{Carter:1973,Racz:1995nh}; (ii)~outside the horizon the signature is Lorentzian, $g_{\varphi\varphi}>0$ off the rotation axis, all components are smooth, and the axis is regular (no conical singularity); (iii)~for $r\to\infty$ the metric approaches the flat metric, with mass $\Mbh$ and angular momentum $a\Mbh$.
The parameter ranges given below are ranges in which (i)--(iii) hold with a non-degenerate horizon ($\kappa_{\rm H}>0$).

\subsection{Classes 1--6:~the Kerr line element with a mass function}
Classes 1--6 share the following line element
\be
ds^2 = - \left( 1- \frac{2 m r}{\Sigma} \right) dt^2 - \frac{4 a m r \sin^2\theta}{\Sigma} dt d\varphi + \frac{\Sigma}{\Delta} dr^2 + \Sigma d\theta^2 + \left(r^2 + a^2 + \frac{2 a^2 m r \sin^2\theta}{\Sigma}\right)\sin^2\theta d\varphi^2\,,
\ee
with $\Sigma = r^2 + a^2 \cos^2\theta$ and $\Delta = r^2 - 2 m(r)\, r + a^2$, where $m(r)$ is the mass function.~For constant $m$ this is the Kerr metric~\cite{Kerr:1963ud}, for a function $m(r)$ that of G\"urses and G\"ursey~\cite{Gurses:1975vu}.~The event horizon is the sphere $r = r_h$, with $r_h$ the largest root of $\Delta(r)=0$, and for $r\to\infty$ the coordinates $(r, \theta, \varphi)$ become the spherical polar coordinates of flat space.

The six classes differ \emph{only} in $m(r)$.~Every $m(r)$ that is smooth and non-negative for $r\ge r_h$, with $r_h$ a simple root of $\Delta$ and $m=\Mbh-\chi/(2r)+\mathcal O(r^{-2})$, for $r\to\infty$, with $\chi$ a constant, satisfies (i)--(iii):~the horizon is regular, with $\Omega_{\rm H}=a/(r_h^2+a^2)$ and $\kappa_{\rm H}=\Delta'(r_h)/[2(r_h^2+a^2)]$, and $\chi$ is the only freedom at the first post-Newtonian order:~the Eddington--Robertson coefficients of the metric~\cite{Will:2014kxa} are $\gamma_{\rm PPN}=1$ and $\beta_{\rm PPN}=1+\chi/(2\Mbh^2)$.~The mass functions and their admissible ranges are
\be
\begin{aligned}
&\text{1.~Kerr:} & m &= \Mbh\,, & & 0 \le a < \Mbh\,, \\
&\text{2.~Kerr--Newman:} & m &= \Mbh - \frac{q^2}{2r}\,, & & a^2 + q^2 < \Mbh^2\,, \\
&\text{3.~Tidal charge:} & m &= \Mbh - \frac{\beta_{\rm t}}{2r}\,,\ \ \beta_{\rm t}<0\,, & & a^2 < \Mbh^2 - \beta_{\rm t}\,, \\
&\text{4.~Bardeen:} & m &= \Mbh \left( \frac{r^2}{r^2+g^2} \right)^{\!3/2}\,, & & 0 < g < g_{\max}(a)\,, \\
&\text{5.~Hayward:} & m &= \Mbh\, \frac{r^3}{r^3+g^3}\,, & & 0 < g < g_{\max}(a)\,, \\
&\text{6.~Free mass function:} & m &= \frac{r}{2} \left[ 1 + \frac{a^2}{r^2} - \xc\, A_0(\xc) \right]\,, \qquad & & A_0 > 0 \ \text{on} \ [0,1]\,, \ \ m \ge 0 \ \text{for} \ r \ge r_h\,,
\end{aligned}
\label{eq:cl-massfunctions}
\ee
with classes 2--5 from Refs.~\cite{Newman:1965my}, \cite{Dadhich:2000am,Aliev:2005bi}, \cite{Bardeen:1968,Bambi:2013ufa} and \cite{Hayward:2005gi,Bambi:2013ufa}, respectively.
The law of class 1 is uniform in $a$ on $0\le a<\Mbh$; it is the prior of the spin if the metric is Kerr.
In class 6, $\xc \equiv 1-r_h/r \in [0,1]$ is the compact radius ($\xc=0$ the horizon, $\xc=1$ spatial infinity), $u \equiv 1-\xc$, and
\be
A_0(\xc) = 1 - \varepsilon_0 u + (a_{00}-\varepsilon_0+k_{00})\,u^2 + \At_0(\xc)\,u^3\,, \qquad
\At_0(\xc) = \cfrac{c_1}{1+\cfrac{c_2 \xc}{1+\cfrac{c_3 \xc}{1+c_4 \xc}}}\,,
\label{eq:cl-A0}
\ee
with $\varepsilon_0 \equiv 2\Mbh/r_h - 1$, $k_{00} \equiv a^2/r_h^2$, $a_{00}$ a free real number, which sets $\chi = a_{00}\,r_h^2$, and $\At_0$ the continued fraction of Refs.~\cite{Rezzolla:2014mua,Konoplya:2016jvv}, without pole on $[0,1]$.

In classes 1--3, $\Delta=r^2-2\Mbh r+a^2+\chi$ with $\chi=0$, $q^2$ and $\beta_{\rm t}$, respectively, and $r_h=\Mbh+\sqrt{\Mbh^2-a^2-\chi}$.~The electric charge $q$ shrinks the horizon, whereas the tidal charge $\beta_{\rm t}<0$, induced by a five-dimensional bulk on a black hole bound to a brane, enlarges it and admits $a>\Mbh$.~In classes 4 and 5, $g$ is the size of the regular core ($m\propto r^3$ for $r\ll g$) that replaces the central singularity, and $g_{\max}(a)$ the value at which the two roots of $\Delta$ merge and the horizon disappears:~$g_{\max}/\Mbh=4/(3\sqrt3)$ (Bardeen) and $(32/27)^{1/3}$ (Hayward) at $a=0$, decreasing to zero for $a\to\Mbh$.~In class 6, $\Delta=r^2\,\xc\,A_0(\xc)$, so $r_h$ is a root by construction, and $A_0>0$ makes it the outermost and a simple one.~Its parameters are $a$, $r_h$, $a_{00}$ and the real coefficients $c_1,\dots,c_4$, which fix $\At_0$ on the horizon ($c_1$), its slope there ($-c_1c_2$) and its shape towards infinity ($c_3$, $c_4$).

\subsection{Class 7:~the Kerr--Sen line element}
\label{sec:cl-sen}
Class 7 has the line element~\cite{Sen:1992ua}, written in the Einstein frame as in Ref.~\cite{Konoplya:2016jvv},
\be
\begin{aligned}
ds^2 = {} & - \left( 1- \frac{2 \Mbh \rho}{\Sigma_b} \right) dt^2 - \frac{4 a \Mbh \rho \sin^2\theta}{\Sigma_b}\, dt\, d\varphi + \frac{\Sigma_b}{\Delta_b}\, d\rho^2 + \Sigma_b\, d\theta^2 \\
& + \left( \rho(\rho+2b) + a^2 + \frac{2 a^2 \Mbh \rho \sin^2\theta}{\Sigma_b} \right) \sin^2\theta\, d\varphi^2\,,
\end{aligned}
\label{eq:cl-sen}
\ee
with $\Sigma_b = \rho(\rho+2b) + a^2\cos^2\theta$ and $\Delta_b = \rho(\rho+2b) - 2\Mbh\rho + a^2$, where $\rho$ is the radial coordinate and $b \equiv q^2/2\Mbh$, with $q$ the charge of the black hole.~For $b=0$ this is the Kerr line element.~The event horizon is the sphere $\rho=\rho_h$, with $\rho_h = \Mbh - b + \sqrt{(\Mbh-b)^2-a^2}$ the largest root of $\Delta_b(\rho)=0$.

The radius $r$ of classes 1--6 is recovered through $r^2 \equiv \rho(\rho+2b)$, i.e.~$\rho = \sqrt{r^2+b^2}-b$, for which $g_{\theta\theta} = r^2+a^2\cos^2\theta$ as before.~In terms of $r$, and with $\Sigma$ and $\Delta$ defined as in classes 1--6, all components except the radial one are those of that line element with
\be
m(r) = \Mbh\, \frac{\sqrt{r^2+b^2}-b}{r} = \Mbh - \frac{\Mbh b}{r} + \mathcal O(r^{-2})\,, \qquad \text{whereas} \qquad g_{rr} = \frac{\Sigma}{\Delta}\, \frac{r^2}{r^2+b^2}\,.
\label{eq:cl-senm}
\ee
The horizon lies at $r_h = \sqrt{\rho_h(\rho_h+2b)}$.

The admissible range is that in which $\Delta_b$ has a non-degenerate largest root,
\be
0 < b < \Mbh\,, \qquad 0 \le a < \Mbh - b\,.
\label{eq:cl-senrange}
\ee
There $m>0$ for all $r$ and the factor $r^2/(r^2+b^2)$ is smooth and positive, so the conditions stated above hold as for classes 1--6; the horizon is regular, with the constant angular velocity $\Omega_{\rm H} = a/(2\Mbh\rho_h)$ and surface gravity $\kappa_{\rm H} = (\rho_h^2-a^2)/(4\Mbh\rho_h^2)$.~This is the exact rotating, charged black hole of the low-energy limit of heterotic string theory, in which gravity is accompanied by a gauge field, a dilaton and an axion.~As in class 2 the charge shrinks the horizon, and Eq.~(\ref{eq:cl-senm}) gives $\chi = 2\Mbh b = q^2$, the value of class 2 at the same charge; the two classes differ only beyond the first post-Newtonian order, through the further terms of $m(r)$ and through $g_{rr}$.

\subsection{Class 8:~the Johannsen line element}
\label{sec:cl-joh}
Class 8 has the line element~\cite{Johannsen:2013szh}
\be
\begin{aligned}
ds^2 = {} & - \frac{\tilde\Sigma \left( \Delta_{\rm K} - a^2 \mathcal A_2^2 \sin^2\theta \right)}{D^2}\, dt^2 - \frac{2 a \left[ (r^2+a^2)\, \mathcal A_1 \mathcal A_2 - \Delta_{\rm K} \right] \tilde\Sigma \sin^2\theta}{D^2}\, dt\, d\varphi \\
& + \frac{\tilde\Sigma}{\Delta_{\rm K}\, \mathcal A_5}\, dr^2 + \tilde\Sigma\, d\theta^2 + \frac{\tilde\Sigma \left[ (r^2+a^2)^2 \mathcal A_1^2 - a^2 \Delta_{\rm K} \sin^2\theta \right] \sin^2\theta}{D^2}\, d\varphi^2\,,
\end{aligned}
\label{eq:cl-joh}
\ee
with
\be
\begin{aligned}
\Delta_{\rm K} &= r^2 - 2\Mbh r + a^2\,, \qquad & \tilde\Sigma &= r^2 + a^2\cos^2\theta + \epsilon_3\, \frac{\Mbh^3}{r}\,, \qquad & D &= (r^2+a^2)\, \mathcal A_1 - a^2 \mathcal A_2 \sin^2\theta\,, \\
\mathcal A_1 &= 1 + \alpha_{13}\, \frac{\Mbh^3}{r^3}\,, \qquad & \mathcal A_2 &= 1 + \alpha_{22}\, \frac{\Mbh^2}{r^2}\,, \qquad & \mathcal A_5 &= 1 + \alpha_{52}\, \frac{\Mbh^2}{r^2}\,.
\end{aligned}
\label{eq:cl-johdef}
\ee
For $\alpha_{13}=\alpha_{22}=\alpha_{52}=\epsilon_3=0$ this is the Kerr line element.~Since $g^{rr} = \Delta_{\rm K}\mathcal A_5/\tilde\Sigma$ and $g_{tt}g_{\varphi\varphi}-g_{t\varphi}^2 = -\Delta_{\rm K}\tilde\Sigma^2\sin^2\theta/D^2$ vanish together, the event horizon is the sphere $r=r_h$ with $r_h = \Mbh+\sqrt{\Mbh^2-a^2}$, the Kerr value, the largest root of $\Delta_{\rm K}(r)=0$.

The admissible range is $0 \le a < \Mbh$ together with, for all $r \ge r_h$,
\be
\tilde\Sigma > 0\,, \qquad \mathcal A_5 > 0\,, \qquad D > 0\,, \qquad (r^2+a^2)^2 \mathcal A_1^2 > a^2 \Delta_{\rm K}\,, \qquad \mathcal A_2 > 0\,.
\label{eq:cl-johcond}
\ee
The first two keep the signature Lorentzian, the third keeps all components finite and, on the axis, implies $\mathcal A_1>0$, the fourth gives $g_{\varphi\varphi}>0$, and the last, which regularity does not require, excludes a horizon that rotates against $a$.~The conditions on $\tilde\Sigma$, $\mathcal A_1$, $\mathcal A_2$ and $\mathcal A_5$ are most restrictive on the horizon and read
\be
\alpha_{13}\,,\ \epsilon_3 > - \left( \frac{r_h}{\Mbh} \right)^{\!3}\,, \qquad \alpha_{22}\,,\ \alpha_{52} > - \left( \frac{r_h}{\Mbh} \right)^{\!2}\,.
\label{eq:cl-johbounds}
\ee
The horizon is then regular, with the constant angular velocity $\Omega_{\rm H} = a\,\mathcal A_2(r_h)/[(r_h^2+a^2)\,\mathcal A_1(r_h)]$ and surface gravity $\kappa_{\rm H} = (r_h-\Mbh)\sqrt{\mathcal A_5(r_h)}/[(r_h^2+a^2)\,\mathcal A_1(r_h)]$.~For $r\to\infty$, $g_{tt} = -1+2\Mbh/r+(2\alpha_{13}-\epsilon_3)\Mbh^3/r^3-2\Mbh a^2\cos^2\theta/r^3+\mathcal O(r^{-4})$ and $g_{t\varphi} = -2\Mbh a\sin^2\theta/r+\mathcal O(r^{-2})$:~the mass and the angular momentum $a\Mbh$ are those of Kerr, as is the term $\propto\cos^2\theta/r^3$ of $g_{tt}$, and $g_{tt}$ has no term $\propto r^{-2}$ ($\chi=0$ in the language of classes 1--6).

This line element was constructed without field equations, as the deformation of Kerr that keeps three constants of motion and a regular exterior.~Its four dimensionless parameters are the deviations of lowest order that asymptotic flatness and the weak-field tests leave free, so they act only beyond the first post-Newtonian order:~$\alpha_{13}$ and $\alpha_{22}$ deform the $(t,\varphi)$ block, $\alpha_{52}$ deforms $g_{rr}$, and $\epsilon_3$ multiplies the whole line element by $\tilde\Sigma/(r^2+a^2\cos^2\theta)$, which leaves light rays unchanged.

The four parameters are drawn from $(-1,1)$ (Sec.~\ref{sec:cl-laws}), inside the limits~(\ref{eq:cl-johbounds}).

\providecommand{\Bt}{\tilde B}
\providecommand{\Wt}{\tilde W}
\providecommand{\Kt}{\tilde K}
\subsection{Class 9:~the general line element to order $\cos^2\theta$}
\label{sec:cl-gen}
Class 9 has the line element~\cite{Konoplya:2016jvv}
\be
ds^2 = - \frac{N^2 - W^2 \sin^2\theta}{K^2}\, dt^2 - 2 W r \sin^2\theta\, dt\, d\varphi + K^2 r^2 \sin^2\theta\, d\varphi^2 + S \left( \frac{B^2}{N^2}\, dr^2 + r^2 d\theta^2 \right)\,,
\label{eq:cl-krz}
\ee
with $S \equiv 1 + a^2\cos^2\theta/r^2$ and four functions $N$, $B$, $W$ and $K$ of $r$ and $\theta$.~Its coordinates are fixed by three conditions:~$g_{r\theta}=0$, $g_{\theta\theta}=r^2+a^2\cos^2\theta$, and $K^2-aW/r=1+a^2/r^2$ on the equator.~The coordinates of classes 1--6 satisfy them, as do those of class 7 in terms of the radius $r$ of Eq.~(\ref{eq:cl-senm}).~The event horizon is the sphere $r=r_h$ on which $N^2=0$.

The functions are kept to order $y^2$, with $y\equiv\cos\theta$ (odd powers vanish for metrics that are symmetric about the equatorial plane, as all classes are),
\be
N^2 = \xc A_0 + A_2 y^2\,, \qquad B = 1 + B_0 + B_2 y^2\,, \qquad W = \frac{W_0 + W_2 y^2}{S}\,, \qquad K^2 - \frac{aW}{r} = 1 + \frac{k_{00}u^2 + K_2 y^2}{S}\,,
\label{eq:cl-polar}
\ee
where $\xc$, $u$, $\varepsilon_0$, $k_{00}$ and $A_0$, with its function $\At_0$, are those of class 6 [Eq.~(\ref{eq:cl-A0})], and
\be
A_2 = K_2 + a_{20} u^3 + \At_2 u^4\,, \quad K_2 = \Kt_2 u^3\,, \quad B_0 = b_{00} u + \Bt_0 u^2\,, \quad B_2 = \Bt_2 u^2\,, \quad W_0 = w_{00} u^2 + \Wt_0 u^3\,, \quad W_2 = \Wt_2 u^3\,,
\label{eq:cl-tilde}
\ee
with six further functions of $\xc$, marked by a tilde.~The constants carry the far field:~$\varepsilon_0$ the mass, $w_{00}\equiv2a\Mbh/r_h^2$ the angular momentum $a\Mbh$, $a_{00}$ the parameter $\chi=a_{00}r_h^2$ of classes 1--6, $b_{00}$ the deviation of $\gamma_{\rm PPN}=1+2b_{00}/(1+\varepsilon_0)$ from one, and $a_{20}\equiv(1+\tfrac32\delta_Q)\,2\Mbh a^2/r_h^3$ the term $-a_{20}\,r_h^3\cos^2\theta/r^3$ of $g_{tt}$, where $\delta_Q$ is the relative deviation of the mass quadrupole from its Kerr value~\cite{Konoplya:2016jvv}.

Conditions (i) and (ii) restrict these functions.~On the axis, the absence of a conical singularity requires $K^2=S$ at $y^2=1$ for all $\xc$, i.e.
\be
\Kt_2 = k_{00}^2 u - k_{00}(1+\varepsilon_0) - \frac{a}{r_h}\, u \left( \Wt_0 + \Wt_2 \right)\,.
\label{eq:cl-axis}
\ee
On the horizon, $N^2$ must vanish for every $y$, and $\Omega_{\rm H}$ and $\kappa_{\rm H}$ must not depend on $y$.
In the truncation at $y^2$, $\kappa_{\rm H}^2$ is a ratio of polynomials in $y^2$, and we require it to be independent of $y$ exactly.
For $a\neq0$, this and Eq.~(\ref{eq:cl-axis}) hold if and only if $\Wt_0$, $\At_2$, $\Wt_2$ and $\Bt_2$ take at $\xc=0$ the values given to them by
\be
\Wt_0 = \frac{a}{r_h} \left[ k_{00} - \varepsilon_0 + \xc\, \hat W_0 \right]\,, \qquad
\At_2 = k_{00} - a_{20} + k_{00}\, \xc\, \hat A_2\,, \qquad
\Wt_2 = \frac{a}{r_h}\, \xc\, u\, \hat W_2\,, \qquad
\Bt_2 = u \left[ \beta_2 + k_{00}\, \xc\, \hat B_2 \right]\,,
\label{eq:cl-param}
\ee
with $\beta_2 \equiv k_{00}\, [1+b_{00}+\Bt_0(0)]\, [\hat A_2(0)-\hat W_0(0)-\hat W_2(0)+\tfrac32(1+\varepsilon_0)\,\delta_Q] / A_0(0)$.~The four functions marked by a hat are free, as are $\At_0$ and $\Bt_0$; the factors $u$ make $\Wt_2$ and $\Bt_2$ vanish at infinity, so that $g_{t\varphi}$ and $g_{rr}$ acquire no further dependence on $\theta$ at order $r^{-2}$.

Class 9 is thus defined by the constants $\varepsilon_0$, $w_{00}$, $a_{00}$, $b_{00}$ and $\delta_Q$ and by the six functions $\At_0$, $\Bt_0$, $\hat W_0$, $\hat A_2$, $\hat W_2$ and $\hat B_2$, each a continued fraction of the form of Eq.~(\ref{eq:cl-A0}) with its own coefficients $c_1,\dots,c_4$.~The admissible range is that in which no continued fraction has a pole on $[0,1]$ and, for all $\xc$ in this interval,
\be
A_0 > 0\,, \qquad \xc A_0 + A_2 > 0 \ \ \text{for} \ \xc>0\,, \qquad 1 + B_0 > 0\,, \qquad 1 + B_0 + B_2 > 0\,, \qquad 1 + k_{00} u^2 + \frac{a}{r_h}\, u\, W_0 > 0\,.
\label{eq:cl-gencond}
\ee
The first two give $N^2>0$, the next two $B>0$ and the last $K^2>0$ for all $\theta$, because $N^2$, $B$ and $K^2S$ are linear in $y^2$ and $K^2=S$ on the axis.~The horizon is then regular, with the constant angular velocity $\Omega_{\rm H} = a/(r_h^2+a^2)$ and surface gravity $\kappa_{\rm H} = A_0(0)/\{2r_h(1+k_{00})[1+b_{00}+\Bt_0(0)]\}$.

Equations~(\ref{eq:cl-krz})--(\ref{eq:cl-tilde}) are the parametrisation of a general stationary and axisymmetric black hole with the above reflection symmetry by Konoplya, Rezzolla and Zhidenko~\cite{Konoplya:2016jvv}, an expansion about the equatorial plane that involves no field equations.
Class 9 assumes that this expansion ends at $y^2$, that its coordinates are regular on the axis and that $\kappa_{\rm H}$ is exactly constant in this truncation;~its horizon then rotates at the $\Omega_{\rm H}$ given above, the value of every metric of classes 1--7.~Metrics whose horizon rotates at another rate, such as those of class 8, are therefore represented only approximately (Sec.~\ref{sec:cl-common}).~Class 9 is the only class with $\gamma_{\rm PPN}\neq1$ and with a free quadrupole and, with class 8, the only one in which $B$ depends on $\theta$ and the frame dragging, $W_0$ and $W_2$, is not tied to $N^2$.

\subsection{Common representation and grid}
\label{sec:cl-common}
A Gaussian process acts on functions sampled on one grid, so all classes are written through the same constants and functions.~We use those of class 9:~the line elements of classes 1--7 are limits of that of class 9, and that of class 8 is one approximately.

The line element of classes 1--6 is that of class 9, Eqs.~(\ref{eq:cl-krz})--(\ref{eq:cl-param}), with
\be
\begin{aligned}
& b_{00} = \delta_Q = 0\,, \qquad a_{00} = \frac{\chi}{r_h^2}\,, \qquad \Bt_0 = \hat W_2 = \hat B_2 = 0\,, \qquad \hat W_0 = \hat A_2 = -(a_{00}+k_{00}-\varepsilon_0) - u\, \At_0\,, \\
& \At_0 = \frac{2(\Mbh-m)/r_h - a_{00}\, u + (a_{00}+k_{00}-\varepsilon_0)\, u^2}{\xc\, u^2}\,,
\end{aligned}
\label{eq:cl-limits}
\ee
where $r_h$ and $a$ are the horizon radius and the spin of each class, which fix $\varepsilon_0=2\Mbh/r_h-1$, $k_{00}=a^2/r_h^2$ and $w_{00}=2a\Mbh/r_h^2$, and $m$ is its mass function at $r=r_h/u$;~the fraction for $\At_0$ is finite at $\xc=0$ and $\xc=1$.~A metric of these classes thus carries one function, $\At_0$.~In classes 1--3 it vanishes and $\varepsilon_0=a_{00}+k_{00}$, so all functions are zero and the class is carried by the constants alone.~In class 6 it is the continued fraction of Eq.~(\ref{eq:cl-A0}).~Class 7, in terms of the radius $r$ of Eq.~(\ref{eq:cl-senm}), is the same with the $m(r)$ given there, $\chi=2\Mbh b$ and, from its $g_{rr}$, $\Bt_0=(r/\sqrt{r^2+b^2}-1)/u^2$.~For classes 1--7 this identification is exact.

Class 8 is the exception.~Its coordinates satisfy the three conditions of Sec.~\ref{sec:cl-gen} only for $\alpha_{13}=\alpha_{22}=\epsilon_3=0$, where it is Kerr with $\Bt_0=(\mathcal A_5^{-1/2}-1)/u^2$.~In general, Eq.~(\ref{eq:cl-joh}) is brought to these coordinates by the construction of Ref.~\cite{Konoplya:2016jvv}, carried to order $y^2$.~On the equator the radius is $r^2=F(\varrho)\equiv(\varrho^2+\epsilon_3\Mbh^3/\varrho)(\varrho^2+a^2)\mathcal A_1/[(\varrho^2+a^2)\mathcal A_1-a^2\mathcal A_2]-a^2$, where $\varrho$ and $\varrho_h=\Mbh+\sqrt{\Mbh^2-a^2}$ denote the radial coordinate and the horizon radius of Sec.~\ref{sec:cl-joh}, written $r$ and $r_h$ there.~Hence $r_h=\sqrt{F(\varrho_h)}\neq\varrho_h$, which requires $F(\varrho_h)>0$ and $dF/d\varrho>0$ for $\varrho\ge\varrho_h$ in addition to Eq.~(\ref{eq:cl-johcond}), and $a_{00}=b_{00}=\delta_Q=0$.~To order $y^2$ the functions so obtained neither satisfy Eq.~(\ref{eq:cl-axis}) nor take the horizon values of Eq.~(\ref{eq:cl-param}):~class 9 has $\Omega_{\rm H}=a/(r_h^2+a^2)$, class 8 in general not.~Class 8 therefore enters as the line element of class 9 with the same constants, $\At_0$ and $\Bt_0$, i.e.~the same $N^2$ and $B$ on the equator, and with $\hat W_0$, $\hat A_2$, $\hat W_2$ and $\hat B_2$ read off from Eq.~(\ref{eq:cl-param}) after $\Wt_0$, $\At_2$, $\Wt_2$ and $\Bt_2$ have each been shifted by the multiple of $u$ that gives it its horizon value.~This regularised metric keeps the far field of Eq.~(\ref{eq:cl-joh}) but not its frame dragging near the horizon; the two coincide for $a=0$ and for $\alpha_{13}=\alpha_{22}=\epsilon_3=0$.

A metric of any class is thus five constants and six functions on $0\le\xc\le1$.~The functions are sampled at $L$ nodes $0=\xc_1<\dots<\xc_L=1$, the same for all classes, so that a metric is the vector
\be
\boldsymbol\phi = \left( \varepsilon_0,\, a_{00},\, b_{00},\, w_{00},\, \delta_Q;\ \At_0(\xc_\ell),\, \Bt_0(\xc_\ell),\, \hat W_0(\xc_\ell),\, \hat A_2(\xc_\ell),\, \hat W_2(\xc_\ell),\, \hat B_2(\xc_\ell) \right) \in \mathbb R^{5+6L}\,.
\label{eq:cl-phi}
\ee
We use the Chebyshev--Lobatto nodes $\xc_\ell=\tfrac12[1-\cos(\pi(\ell-1)/(L-1))]$, which contain the horizon and infinity and are densest there.~Between the nodes we interpolate each function with the polynomial of degree $L-1$ through its $L$ node values, evaluated in barycentric form; on Chebyshev--Lobatto nodes this interpolation is accurate for smooth functions and free of the large oscillations of equidistant nodes~\cite{Berrut:2004,Grandclement:2007sb}.~We use $L=32$, for which the members of all classes and the data predicted from them are reproduced to well below the data errors.~The grid is the same for all metrics although each has its own horizon:~$\xc$ is measured in units of $r_h$, and $r_h=2\Mbh/(1+\varepsilon_0)$ is itself part of $\boldsymbol\phi$; the horizon radius of Sgr~A* is not measured and is not fixed.~Conversely, every $\boldsymbol\phi$, with its functions interpolated between the nodes, defines through Eqs.~(\ref{eq:cl-krz})--(\ref{eq:cl-param}) a line element that is flat for $r\to\infty$, has a regular axis and has constant $\Omega_{\rm H}$ and $\kappa_{\rm H}$ on its horizon; it is an admissible metric if $1+\varepsilon_0>0$ and the inequalities~(\ref{eq:cl-gencond}) hold, which we test at 201 equidistant values of $\xc$.
In terms of $\boldsymbol\phi$, a metric is Kerr if and only if
\be
a_{00} = b_{00} = \delta_Q = 0\,, \qquad \At_0 = \Bt_0 = \hat W_0 = \hat A_2 = \hat W_2 = \hat B_2 = 0\,, \qquad
\delta_{\rm K} \equiv \varepsilon_0 - \frac{w_{00}^2}{(1+\varepsilon_0)^2} = 0\,,
\label{eq:cl-kerr}
\ee
where $w_{00}^2/(1+\varepsilon_0)^2 = a^2/r_h^2 = k_{00}$.

\subsection{Laws of the classes}
\label{sec:cl-laws}
The parameters in which the line element of a class is written are proposed uniformly in a box (Table~\ref{tab:cl-laws}), and a proposal is kept if (a)~it lies in the admissible range of its line element and, in classes 6 and 9, every continued fraction, written as the ratio of a linear and a quadratic polynomial, has a denominator of at least $\tfrac12$ on $[0,1]$; (b)~its vector $\boldsymbol\phi$ satisfies the inequalities~(\ref{eq:cl-gencond}); (c)~its horizon radius in the common coordinates is $r_h\ge\Mbh$; and (d)~its six functions do not exceed 10 in absolute value at the nodes.

Where the admissible range is bounded by itself, the box is the smallest one that contains that range, and nothing is chosen (classes 1, 2, 4, 5 and 7).~Where it is not --- the tidal charge, the parameters of class 8, and the constants and continued-fraction coefficients of classes 6 and 9 --- the box is a choice:~deviations from Kerr of order one in units of $\Mbh$.~Conditions (c) and (d) are needed because a class enters through its mean and its kernel (Sec.~\ref{sec:mkgp}), which must be finite:~in class 7 the horizon shrinks to a point in the common radius for $b\to\Mbh$, so that $\varepsilon_0$ has no finite variance, and the same happens at one edge of class 8; (c) removes these ends, and no class then has a smaller horizon than extremal Kerr.~Condition (d) acts on class 8 only and removes $0.6\,\%$ of it; in that class the four parameters stay uniform to within $10\,\%$.~Class 9 has 29 parameters, so that the $6\,\%$ of its box that is kept amounts to $91\,\%$ of the range per parameter; the central $95\,\%$ of every parameter covers more than nine tenths of its box.~The boxes, the numbers in (a), (c) and (d) and the weights of the classes are, besides the choice of the classes, the whole free input of the prior;~Sec.~\ref{sec:prior-dep} shows how the results change with the width that they give to the Gaussian process and with the classes.

\begin{table*}[t]
\caption{The laws of the classes:~uniform on the part of the box in which conditions (a)--(d) of Sec.~\ref{sec:cl-laws} hold.~Lengths in units of $\Mbh$, $\beta_{\rm t}$ in units of $\Mbh^2$.~Last column:~the fraction of the box that is kept.}
\label{tab:cl-laws}
\begin{ruledtabular}
\begin{tabular}{llc}
Class & Box & Kept \\
\hline
1 Kerr & $0\le a<1$ & $100\,\%$ \\
2 Kerr--Newman & $0\le a<1$,\ \ $0\le q<1$ & $79\,\%$ \\
3 Tidal charge & $0\le a<\sqrt2$,\ \ $-1<\beta_{\rm t}<0$ & $87\,\%$ \\
4 Bardeen & $0\le a<1$,\ \ $0<g<4/(3\sqrt3)$ & $72\,\%$ \\
5 Hayward & $0\le a<1$,\ \ $0<g<(32/27)^{1/3}$ & $79\,\%$ \\
6 Free mass function & $0\le a<1$,\ \ $1<r_h<2.5$,\ \ $-0.5<a_{00}<1$, & $56\,\%$ \\
 & $|c_1|<0.5$,\ \ $|c_2|,|c_3|,|c_4|<1$ & \\
7 Kerr--Sen & $0\le a<1$,\ \ $0<b<1$ & $45\,\%$ \\
8 Johannsen & $0\le a<1$,\ \ $|\alpha_{13}|,|\alpha_{22}|,|\alpha_{52}|,|\epsilon_3|<1$ & $85\,\%$ \\
9 General line element & $a$, $r_h$, $a_{00}$ as in class 6,\ \ $|b_{00}|<0.5$,\ \ $|\delta_Q|<1$, & $6\,\%$ \\
 & $c_1,\dots,c_4$ as in class 6 for each of the six functions & \\
\end{tabular}
\end{ruledtabular}
\end{table*}

\section{Multi-kernel Gaussian process}
\label{sec:mkgp}
The non-Kerr classes of Sec.~\ref{sec:prior} enter the analysis through one Gaussian process, constructed in Secs.~\ref{sec:mk-class} and \ref{sec:mk-gp}; the draws of the prior of Eq.~(\ref{eq:prior-mix}) are then weighted with the likelihood of the data (Sec.~\ref{sec:reweight}):~the data depend nonlinearly on $\vphi$, so the process is not conditioned on them in closed form~\cite{Rasmussen:2006}.

\subsection{Mean and kernel of a class}
\label{sec:mk-class}
Class $i$ ($i=1,\dots,N_{\rm c}$), together with the law of its parameters, is a probability distribution $\mathcal C_i$ of the vector $\vphi$; $\vphi\sim \mathcal C_i$ denotes one metric drawn at random from class $i$.
For a quantity $\mathcal G(\vphi)$ computed from a metric, $\EE_{\vphi\sim \mathcal C_i}[\mathcal G(\vphi)]$ denotes its expectation over $\mathcal C_i$.
The mean and the kernel of class $i$ are the vector and the matrix
\be
\mv_i=\EE_{\vphi\sim \mathcal C_i}[\vphi]\,,\qquad
\Kk_i=\EE_{\vphi\sim \mathcal C_i}\big[(\vphi-\mv_i)(\vphi-\mv_i)^{\top}\big]\,.
\label{eq:mk-class}
\ee
Both are estimated from $n_i=10^{4}$ independent draws $\vphi^{(1)},\dots,\vphi^{(n_i)}\sim \mathcal C_i$,
\be
\hat\mv_i=\frac1{n_i}\sum_{n=1}^{n_i}\vphi^{(n)}\,,\qquad
\hat\Kk_i=\frac1{n_i-1}\sum_{n=1}^{n_i}\big(\vphi^{(n)}-\hat\mv_i\big)\big(\vphi^{(n)}-\hat\mv_i\big)^{\top}\,.
\label{eq:mk-est}
\ee

\subsection{One Gaussian process for the non-Kerr classes}
\label{sec:mk-gp}
A Gaussian process is a probability distribution over functions whose values at any finite set of points are jointly normal. It is fixed by its mean and its covariance, the kernel~\cite{Rasmussen:2006}.~On the grid, it is a normal distribution $\mathcal N(\mv,\Kk)$ of the vector $\vphi$, with density
\be
\mathcal N(\vphi;\mv,\Kk)=\frac{\exp\big[-\tfrac12(\vphi-\mv)^{\top}\Kk^{-1}(\vphi-\mv)\big]}{\sqrt{\det(2\pi\Kk)}}\,.
\label{eq:mk-normal}
\ee

Let $\mathcal C$ be the mixture of the eight non-Kerr classes with equal weights:~a draw from $\mathcal C$ is a draw from a class $i$ chosen at random with probability $\wcl{i}{}=\tfrac18$.
Averages over $\mathcal C$ are thus the weighted averages over the classes, $\EE_{\vphi\sim \mathcal C}[\mathcal G(\vphi)]=\sum_{i\ge2}\wcl{i}\,\EE_{\vphi\sim \mathcal C_i}[\mathcal G(\vphi)]$.
Its mean and its kernel are
\be
\bar\mv=\sum_{i=2}^{N_{\rm c}}\wcl{i}\,\mv_i\,,\qquad
\bar\Kk=\sum_{i=2}^{N_{\rm c}}\wcl{i}\,\Big[\Kk_i+(\mv_i-\bar\mv)(\mv_i-\bar\mv)^{\top}\Big]\,.
\label{eq:mk-meankernel}
\ee
The first term of $\bar\Kk$ is the spread within the classes, the second the spread between the class means; unlike the usual parametric kernels~\cite{Rasmussen:2006}, $\bar\Kk$ thus has no free parameters.

We choose the mean of the process such that a draw lies above and below Kerr with equal probability in each quantity of Eq.~(\ref{eq:cl-kerr}). The mean $\bar\mv$ of the classes [Eq.~(\ref{eq:mk-meankernel})] does not have this property, as the classes deviate from Kerr more often in one direction than in the other.
The mean matters beyond this symmetry:~the likelihood depends on a draw only through the advance of the pericentre and the size of the shadow (Sec.~\ref{sec:reweight}), so that for given values of these two the posterior is the prior conditioned on them, and the rest of the metric follows from its kernel and its mean. A Gaussian process conditioned on data behaves in the same way:~away from the data its predictions tend to its mean function, which should therefore carry the expected physics~\cite{Sarmiento:2026ycb}. Here this is the metric from which the alternatives deviate, the Kerr metric.
We therefore shift $\bar\mv$ onto Kerr and obtain, with the entries ordered as in Eq.~(\ref{eq:cl-phi}),
\be
\mv_{\rm K}=\left(m_\varepsilon,\,0,\,0,\,\bar m_w,\,0;\ 0,\dots,0\right)\,,\qquad
{\rm Prob}_{\vphi\sim\mathcal N(\mv_{\rm K},\bar\Kk)}\big[\delta_{\rm K}(\vphi)>0\big]=\tfrac12\,,
\label{eq:mk-meankerr}
\ee
where $\bar m_w$ is the entry of $\bar\mv$ for $w_{00}$, which carries the spin, and $m_\varepsilon$ is fixed by the second condition.~We define the multi-kernel Gaussian process, whose kernel is a weighted sum of those of the classes, as the Gaussian process with the mean $\mv_{\rm K}$ and the kernel $\bar\Kk$\footnote{Notice that $\bar\Kk$ is a valid kernel (positive semi-definite), being a sum of the covariances $\Kk_i$ and of the outer products $(\mv_i-\bar\mv)(\mv_i-\bar\mv)^{\top}$, all with positive weights.~Furthermore, among all Gaussian processes, one with the mean $\bar\mv$ and the covariance $\bar\Kk$ of the classes is the closest to them, in the sense of the smallest Kullback--Leibler divergence from $\mathcal C$~\cite{Bishop:2006};~$P_{\rm MK}$ keeps this covariance and moves the mean onto Kerr.},
\be
P_{\rm MK}=\mathcal N(\mv_{\rm K},\bar\Kk)\,.
\label{eq:mk-def}
\ee

Let $\boldsymbol e_l$ be the orthonormal eigenvectors of $\bar\Kk$ and $\nu_l\ge0$ its eigenvalues, $\bar\Kk\,\boldsymbol e_l=\nu_l\,\boldsymbol e_l$, and let $\xi_l$ be independent standard normal numbers. Then
\be
\vphi=\mv_{\rm K}+\sum_l\sqrt{\nu_l}\;\xi_l\,\boldsymbol e_l\ \sim\ P_{\rm MK}\,:
\label{eq:mk-draw}
\ee
a draw is the mean plus fixed shapes $\boldsymbol e_l$, each multiplied by its own random amplitude (the Karhunen--Lo\`eve expansion~\cite{Loeve:1978}).~Of the $5+6L=197$ eigenvalues, 47 are different from zero:~$\bar\Kk$ is singular, the draws lie in the 47-dimensional space of the $\boldsymbol e_l$ with $\nu_l>0$, and Eq.~(\ref{eq:mk-normal}) holds in this space.~Six directions carry $90\,\%$ of the trace of $\bar\Kk$ and 14 carry $99\,\%$.~A draw is thus described by about ten amplitudes, with shapes set by the classes.
The same distribution is obtained as
\be
\vphi=\mv_{\rm K}+\sum_{i=2}^{N_{\rm c}}\sqrt{\wcl{i}}\;\big[\boldsymbol\eta_i+\zeta_i\,(\mv_i-\bar\mv)\big]\,,\qquad
\boldsymbol\eta_i\sim\mathcal N(0,\Kk_i)\,,\quad \zeta_i\sim\mathcal N(0,1)\,,\quad\text{all independent}\,,
\label{eq:mk-blend}
\ee
which shows that every draw contains a deviation with the covariance of every class; it carries no specific class label and is not a member of any class.~Of these draws, $97\,\%$ are admissible metrics (Sec.~\ref{sec:cl-common}); only these enter the prior~(\ref{eq:prior-mix}).

A draw of $P_{\rm MK}$ is never exactly a Kerr metric, since by Eq.~(\ref{eq:cl-kerr}) the Kerr metrics form a one-parameter family (the spin); they therefore enter the prior (\ref{eq:prior-mix}) as a separate part. With $\Ltot(\vphi)$ the likelihood of the data (Sec.~\ref{sec:reweight}), the posterior probability of Kerr is
\be
P({\rm Kerr}\,|\,{\rm data})=\frac{p\,Z_{\rm K}}{p\,Z_{\rm K}+(1-p)\,Z_{\rm MK}}\simeq\sum_{n\,\in\,{\rm Kerr}}\wdr{n}\,,
\label{eq:mk-pkerr}
\ee
where the evidences $Z_{\rm K}$ and $Z_{\rm MK}$ are the averages of $\Ltot$ over the members of class 1 and over the admissible draws of $P_{\rm MK}$, and the sum runs over the weights [Eq.~(\ref{eq:rew-weight})] of the Kerr draws. Unlike this probability, the evidence ratio $Z_{\rm K}/Z_{\rm MK}$, the Bayes factor~\cite{Kass:1995loi}, does not depend on $p$, so we quote it as well; both depend on the width of the Gaussian process (Sec.~\ref{sec:prior-dep}).

\section{Reweighting}
\label{sec:reweight}
We draw $N_{\rm d}=10^{4}$ vectors $\vphi^{(n)}$, $n=1,\dots,N_{\rm d}$, from the prior $P_0$ of Eq.~(\ref{eq:prior-mix}):~$p\,N_{\rm d}=5000$ of them are members of class 1, i.e.~exact Kerr metrics, and $5000$ are admissible draws of $P_{\rm MK}$ [Eq.~(\ref{eq:mk-draw}), Sec.~\ref{sec:cl-common}]; of these, $11\,\%$ have $|a|>\Mbh$ and $13\,\%$ have $a<0$, which the Gaussian process does not exclude.
The data change the weight of a draw, from $1/N_{\rm d}$ to
\be
\wdr{n}=\frac{\Ltot(\vphi^{(n)})}{\sum_{n'=1}^{N_{\rm d}}\Ltot(\vphi^{(n')})}\,,
\label{eq:rew-weight}
\ee
where the total likelihood of the data $\Ltot(\vphi)$ is defined below.
The weighted draws are the posterior:~the distribution of any quantity $\mathcal G(\vphi)$ (a constant, a function at a node, a metric component at a point) is that of its values $\mathcal G(\vphi^{(n)})$ with the weights $\wdr{n}$.
In the prior all weights are $1/N_{\rm d}$, and the bands are quantiles of these distributions.

The data that form the posterior are the advance of the pericentre of stars, $\Ladv$ [Eq.~(\ref{eq:adv-like}), Sec.~\ref{sec:dat-adv}], and the size of the shadow, $\Lshd$ [Eq.~(\ref{eq:rew-Lsh}), Sec.~\ref{sec:dat-shadow}].~Their total likelihood is
\be
\Ltot(\vphi)=\Ladv(\vphi)\,\Lshd(\vphi)\,,
\label{eq:rew-ltot}
\ee
the two taken as independent.~Both data are measured relative to a Schwarzschild black hole of the same mass [Eqs.~(\ref{eq:adv-f}) and (\ref{eq:rew-delta})], so the mass and the distance of Sgr~A* are not parameters of the weighting; they are contained in the data.~To show what each datum does, the weights of Eq.~(\ref{eq:rew-weight}) are also formed with $\Ladv$ alone and with $\Lshd$ alone in the place of $\Ltot$.

\begin{table*}[t]
\caption{The data and the likelihood into which each datum enters; for the advance, the stars of the fit (Sec.~\ref{sec:dat-adv}).}
\label{tab:data}
\begin{ruledtabular}
\begin{tabular}{llll}
Datum & Value & Ref. & Enters \\
\hline
Advance of the pericentre of S2, S29, S38 and S55, $\hat f\pm\sigma_f$ & $1.135\pm0.110$ & \cite{GRAVITY:2024tth} & $\Ladv$, all stars \\
Advance of the pericentre of S2, $\hat f\pm\sigma_f$ & $0.918\pm0.128$ & \cite{GRAVITY:2024tth} & $\Ladv$, S2 alone \\
Size of the shadow, $\hat\delta\pm\sigma_\delta$ & $-0.08\pm0.09$ & \cite{EventHorizonTelescope:2022xqj} & $\Lshd$ \\
\end{tabular}
\end{ruledtabular}
\end{table*}

For every weighting we quote
\be
 D_{\rm KL}=\sum_{n=1}^{N_{\rm d}}\wdr{n}\,\log_2\!\big(N_{\rm d}\,\wdr{n}\big)\,,\qquad
N_{\rm eff}=\bigg(\sum_{n=1}^{N_{\rm d}}\wdr{n}^{\,2}\bigg)^{-1}\,,
\label{eq:rew-diag}
\ee
the information gained over the prior (the Kullback--Leibler divergence), in bits, and the effective number of draws (Table~\ref{tab:rew-info}).
For scale, halving the width of one Gaussian direction is $0.46$ bits.

\subsection{The advance of the pericentre}
\label{sec:dat-adv}
The pericentre of an orbit is its point of closest approach; in general relativity it advances from one revolution to the next.~At the stars, $r\gtrsim10^{3}\,\Mbh$, a draw $\vphi$ acts through its far field, which beyond the mass is fixed by the two Eddington--Robertson parameters~\cite{Will:2014kxa}, which measure the curvature of space produced by the mass ($\gppn$) and the nonlinearity of $g_{tt}$ ($\bppn$)
\be
\gppn=1+\frac{2\,b_{00}}{1+\varepsilon_0}\,,\qquad
\bppn=\gppn+\frac{2\,a_{00}}{(1+\varepsilon_0)^{2}}\,,
\label{eq:adv-ppn}
\ee
both equal to one for every Kerr metric [Eq.~(\ref{eq:cl-kerr})].
A bound orbit with semi-major axis $a_s$ and eccentricity $e_s$ then advances its pericentre per revolution by~\cite{Will:2014kxa}
\be
\Delta\omega=f\,\frac{6\pi\,\Mbh}{a_s\,(1-e_s^{2})}\,,\qquad
f(\vphi)\equiv\frac{2+2\,\gppn-\bppn}{3}
=1+\frac23\left[\frac{b_{00}}{1+\varepsilon_0}-\frac{a_{00}}{(1+\varepsilon_0)^{2}}\right]\,.
\label{eq:adv-f}
\ee
The factor $f$ is a property of the metric and not of the orbit:~the stars differ in $a_s$ and $e_s$, i.e.~in the Schwarzschild value, and a draw multiplies the advance of every one of them by the same $f$.
Every Kerr draw has $f=1$ (frame dragging changes the advance of S2 by at most $3\,\%$, Appendix~\ref{ap:advance}, and is neglected).

The GRAVITY Collaboration multiplies the first post-Newtonian term of the equation of motion by a factor $f_{\rm SP}$ ($f_{\rm SP}=0$:~Kepler orbit; $f_{\rm SP}=1$:~Schwarzschild) and fits it to the positions and redshifts of S2, S29, S38 and S55~\cite{GRAVITY:2024tth}, the four stars for which it has data around a pericentre passage, and to those of S2 alone.~The two results, $\hat f\pm\sigma_f$, are given in Table~\ref{tab:data}; the posterior is formed with that of the four stars (``all stars''), which has the smaller error and is the best constraint of Ref.~\cite{GRAVITY:2024tth}, and that of S2 alone is shown beside it.~Both fits contain the same data of S2, so the two values are not combined.
The secular effect of the first post-Newtonian term is the advance, so we identify $f_{\rm SP}$ with $f$ and give the draw the likelihood
\be
\Ladv(\vphi)=\exp\left\{-\frac{\big[f(\vphi)-\hat f\,\big]^{2}}{2\,\sigma_f^{2}}\right\}\,.
\label{eq:adv-like}
\ee
This takes the published interval as the likelihood of $f$ and relies on the orbit model of Ref.~\cite{GRAVITY:2024tth}, which contains no extended mass.
Appendix~\ref{ap:advance} gives the far field of a draw, the equation of motion behind $f_{\rm SP}$ and the terms that are neglected.

\subsection{The shadow}
\label{sec:dat-shadow}
On the image plane of a distant observer the directions from which no light can arrive fill a dark region, the shadow.
For an observer at the inclination $i$ to the symmetry axis, $\mu\equiv\cos i$, the critical curve is the boundary on the image plane between the rays that come from the horizon and those that come from infinity.
Its size is fixed by the metric where light can circle the black hole, at $r=3\Mbh$ for a Schwarzschild black hole, a thousand times closer than the stars.

For a Schwarzschild black hole the critical curve is a circle of radius $3\sqrt3\,\Mbh$ for every observer.~For a draw it is found by integrating Eq.~(\ref{eq:rays}) backwards from the observer in the metric of the draw, without the far-field approximation, and bisecting in the image radius; for a Kerr draw it is known in closed form~\cite{Bardeen:1973} (Appendix~\ref{ap:shadow}).
With $r_{\rm sh}(\psi)$ its radius from its centre at the image angle $\psi$, in units of $\Mbh$,
\be
\delta(\vphi,\mu)\equiv\frac{2\,\langle r_{\rm sh}\rangle_\psi}{6\sqrt3}-1
\label{eq:rew-delta}
\ee
is the deviation of the shadow diameter from that of a Schwarzschild black hole of the same mass, with $\langle r_{\rm sh}\rangle_\psi$ the mean of $r_{\rm sh}$ over $\psi$.~For the Kerr draws $-0.07<\delta\le0$, depending on the spin and on $\mu$.

The Event Horizon Telescope measures the angular diameter of the bright ring in its image of Sgr~A*~\cite{EventHorizonTelescope:2022wkp}.~Calibrated with simulated images of Kerr and non-Kerr black holes, the ring gives the angular diameter $d_{\rm sh}$ of the shadow, and the stars give the angular size of the mass, $\theta_g\equiv\Mbh/R_0$ with $R_0$ the distance.~From the two, $\delta=d_{\rm sh}/(6\sqrt3\,\theta_g)-1$, that collaboration finds~\cite{EventHorizonTelescope:2022xqj} the value $\hat\delta\pm\sigma_\delta$ given in Table~\ref{tab:data}, with $\theta_g$ from the stellar orbits observed with the Very Large Telescope Interferometer (VLTI), the more precise of the two available values of $\theta_g$~\cite{EventHorizonTelescope:2022wkp}; the value from the Keck telescopes serves as a check in Sec.~\ref{sec:results}.~The calibration is assumed there to hold for every metric that has a shadow~\cite{EventHorizonTelescope:2022wkp}; we make the same assumption for the draws, which is supported by images computed for non-Kerr metrics, whose bright rings follow the size of the shadow~\cite{Younsi:2021dxe}.

The inclination of the symmetry axis of the draw to the line of sight is not known.~We take the direction of the axis as isotropic, i.e.~$\mu$ uniform on $[0,1]$ (the metric is symmetric about its equatorial plane), and integrate over it,
\be
\Lshd(\vphi)=\int_0^1 d\mu\;\exp\left\{-\frac{\big[\delta(\vphi,\mu)-\hat\delta\,\big]^{2}}{2\,\sigma_\delta^{2}}\right\}\,.
\label{eq:rew-Lsh}
\ee
The integral over $\mu$ matters little:~between $i=27^\circ$ and $i=84^\circ$, $\delta$ changes by less than $0.03$ for $95\,\%$ of the non-Kerr draws and by less than $0.02$ for every Kerr draw, a third of $\sigma_\delta$ or less.
The mass-to-distance ratio in $\hat\delta$ and the value $\hat f$ come from the same collaboration; their correlation is neglected:~$\theta_g$ is known to $0.4\,\%$~\cite{EventHorizonTelescope:2022xqj}, whereas $\sigma_\delta$ is $9\,\%$ of the diameter.

\subsection{The redshifts of the stars}
\label{sec:dat-z}
The redshifts $1+z$ of the stars can be computed for every draw and would enter the posterior as one more factor of $\Ltot$.~They are not among the data of this paper:~at their present errors they do not distinguish the draws.~For light emitted by a star and received by an observer,
\be
\begin{aligned}
1+z&=\sqrt{\frac{\big(g_{tt}+2\,g_{ti}\,\ve^i+g_{ij}\,\ve^i\ve^j\big)\at{\rm obs}}{\big(g_{tt}+2\,g_{ti}\,\vs^i+g_{ij}\,\vs^i\vs^j\big)\at{\rm star}}}\;\frac{\big(1-\kappa_i\vs^i\big)\at{\rm star}}{\big(1-\kappa_i\ve^i\big)\at{\rm obs}}\\[1mm]
&\simeq\frac{1-\big[1+(1+\gppn)\,U\big]\,\hat k\cdot\vs}{\sqrt{1-2U+2\,\bppn U^{2}-(1+2\,\gppn U)\,|\vs|^{2}}}\,,
\end{aligned}
\label{eq:z}
\ee
where $\vs^i$ and $\ve^i$ are the coordinate velocities $dx^i/dt$ of the star and of the observer, and $\kappa_i\equiv k_i/E$ is the wave covector of the light in units of its conserved energy $E=-k_t$.~The first form holds in the metric of any draw.~The second is its far field [Eq.~(\ref{eq:adv-far})], which suffices at the stars, in the isotropic coordinates of Eq.~(\ref{eq:adv-eom}):~$U\equiv\Mbh/\bar r$ at the star, $\hat k$ is the direction of the ray there, and the factors of the observer are absorbed in a zero point of the velocities.

To first order, $z=\hat n\cdot\vs+\tfrac12|\vs|^{2}+U$ for every draw, with $\hat n$ the direction from the observer to the black hole:~the term $2\Mbh/r$ of $g_{tt}$ is common to all metrics of the same mass.~The gravitational redshift measured for S2~\cite{GRAVITY:2018ofz,Do:2019txf} thus confirms a term that all draws share.~The draws differ through $\gppn$ and $\bppn$:~in the advance of the pericentre, which Ref.~\cite{GRAVITY:2024tth} fits to positions and redshifts together and which $\Ladv$ therefore contains, and in terms of order $U|\vs|$, which for S2 at its pericentre is $3$~km\,s$^{-1}$.~Over the non-Kerr part of the prior ($|\gppn-1|<0.4$ and $-1.7<\bppn-1<1.0$ for $95\,\%$ of the draws) these terms are about $1$~km\,s$^{-1}$, whereas the public redshifts of S2 have errors of $13$~km\,s$^{-1}$ and more~\cite{Gillessen:2017jxc,Do:2019txf,Chu:2017gvt,Saida:2019mcz}.~The redshifts would distinguish the draws once these differences are as large as the errors:~for S2 this requires errors of about $1$~km\,s$^{-1}$. Since the differences grow as $U|\vs|\propto r_p^{-3/2}$ with the pericentre distance $r_p$, a star that passes about five times closer than S2 would make these differences as large as the present errors\footnote{The star S301 passes ten times closer, but its redshift has not been measured yet~\cite{Dayem:2026ktt}.}.

\section{Results}
\label{sec:results}
\subsection{The probability of Kerr}
\begin{figure}[t]
\centering
\includegraphics[width=0.45\textwidth]{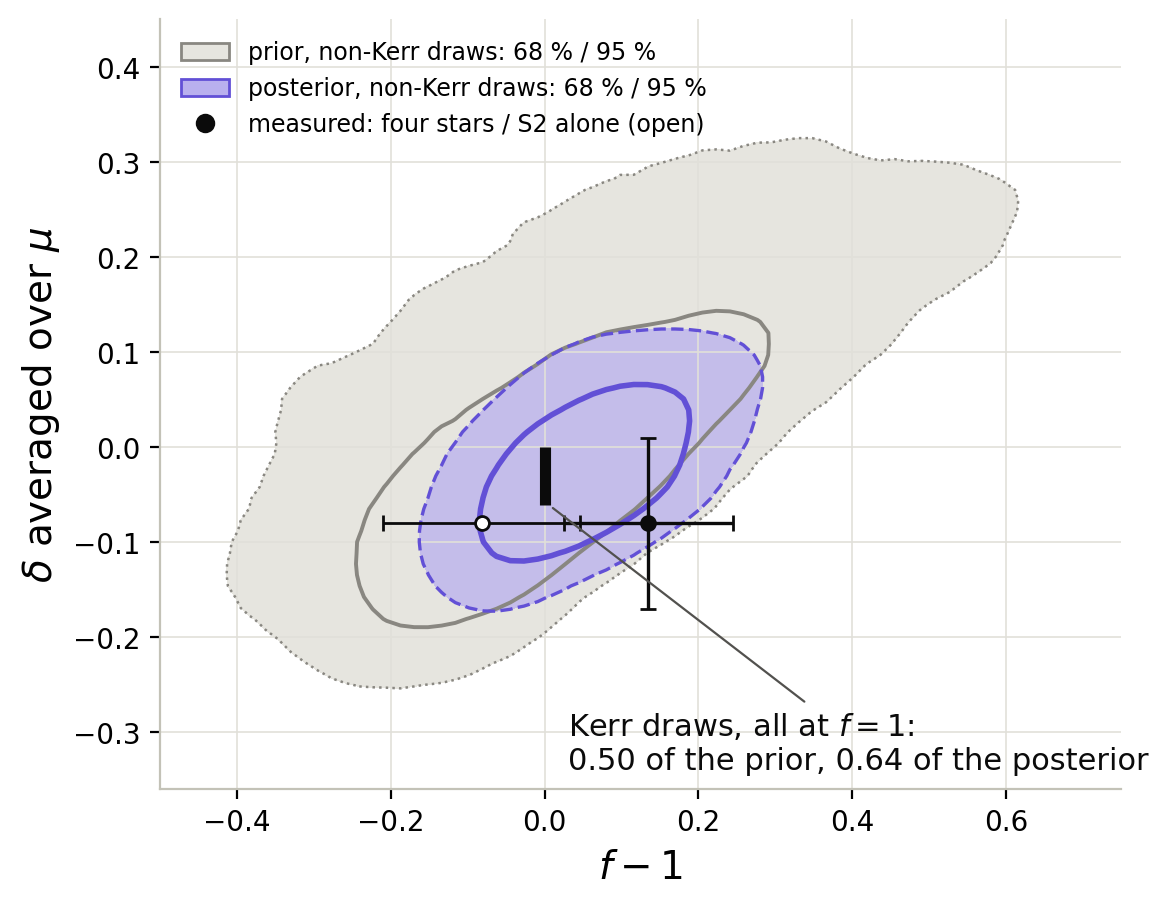}
\caption{The draws in the plane of $f-1$ and $\delta$ averaged over $\mu$, with the posterior under $\Ladv\Lshd$ with all stars.~Contours:~$68\,\%$ solid, $95\,\%$ dotted (prior) or dashed (posterior).~Measured values with their errors from Table~\ref{tab:data}.}
\label{fig:res-plane}
\end{figure}

Every Kerr draw has $f=1$ and $-0.06\le\delta\le0$ averaged over $\mu$, close to both measured values (Fig.~\ref{fig:res-plane}).~The Kerr draws therefore gain weight, and non-Kerr draws with $f$ far from $\hat f$ or with a large shadow lose it:~$P({\rm Kerr}\,|\,{\rm data})=0.644\pm0.004$ and $Z_{\rm K}/Z_{\rm MK}=1.81\pm0.03$, with errors from the finite number of draws.~The preference is weak, as in comparisons of named solutions~\cite{Navarrete:2026zyu,Bambhaniya:2026slo}, and with the present errors it could not be strong:~data exactly at the values of Kerr would give at most $0.72$ (Sec.~\ref{sec:sensitivity}).~For the non-Kerr draws alone, the $95\,\%$ ranges of $f-1$ and $\delta$ shrink from $(-0.31,\,+0.55)$ to $(-0.11,\,+0.22)$ and from $(-0.18,\,+0.40)$ to $(-0.13,\,+0.09)$ (all draws:~Table~\ref{tab:rew-info}).~Other choices of the data change little:~with $\hat\delta=-0.04^{+0.09}_{-0.10}$, obtained with the mass-to-distance ratio from the orbits observed with Keck~\cite{EventHorizonTelescope:2022xqj}, or with the earlier $\hat f=1.10\pm0.19$ from S2~\cite{GRAVITY:2020gka}, the evidence ratio is $1.75$ instead of $1.81$.

The two data together favour Kerr more than the two separately:~the evidence ratio is $1.18$ for the advance alone, $1.36$ for the shadow alone and $1.81$ for both, more than the product, $1.60$ (Table~\ref{tab:rew-info}).~The reason is that among the non-Kerr draws a larger advance goes with a larger shadow (Fig.~\ref{fig:res-plane}; correlation coefficient $0.71$):~a positive $\chi$, such as a charge, lowers both, a negative one, such as a tidal charge, raises both.~The measured values lie against this trend, with $\hat f>1$ and $\hat\delta<0$, so that a non-Kerr draw that fits the advance tends to fit the shadow worse.

If the measured advance lay as far below one as it lies above it, $\hat f=0.865\pm0.110$, the evidence ratio would be only $1.10\pm0.02$.~The unequal tails of the prior are not the cause:~with the prior made symmetric in $f$ by weights on the non-Kerr draws, the two cases give $1.72$ and $1.15$.~Since $\hat f$ differs from one by only $1.2\,\sigma_f$, the gain is not yet significant.~The trend is a property of the classes:~some link the advance to the shadow through one parameter, such as a charge, others change the shadow alone, as classes 4, 5 and 8 do~\cite{EventHorizonTelescope:2020qrl}.~What the shadow implies for the far field thus depends on the alternatives that are admitted~\cite{Volkel:2020xlc}:~a single class fixes it, the prior used here averages over the eight.

\begin{table*}[t]
\caption{What each datum does to the $N_{\rm d}=10^{4}$ draws of $P_0$:~$D_{\rm KL}$ and $N_{\rm eff}$ [Eq.~(\ref{eq:rew-diag})], $P({\rm Kerr}\,|\,{\rm data})$ and $Z_{\rm K}/Z_{\rm MK}$ [Eq.~(\ref{eq:mk-pkerr})], and the central $95\,\%$ ranges of $f-1$ and of $\delta$ averaged over $\mu$, for all draws.~$\Lshd$ uses no star.~Errors from the finite number of draws:~at most $0.006$ in $D_{\rm KL}$, $0.004$ in $P({\rm Kerr}\,|\,{\rm data})$ and $0.03$ in $Z_{\rm K}/Z_{\rm MK}$.}
\label{tab:rew-info}
\begin{ruledtabular}
\begin{tabular}{llcccccc}
Stars & Likelihood & $D_{\rm KL}$ [bits] & $N_{\rm eff}/N_{\rm d}$ & $P({\rm Kerr}\,|\,{\rm data})$ & $Z_{\rm K}/Z_{\rm MK}$ & $f-1$ & $\delta$ \\
\hline
 & none (prior) & $0$ & $1$ & $0.500$ & $1$ & $(-0.25,\,+0.41)$ & $(-0.15,\,+0.28)$ \\
 & $\Lshd$ & $0.192$ & $0.85$ & $0.576$ & $1.36$ & $(-0.24,\,+0.15)$ & $(-0.15,\,+0.05)$ \\
all & $\Ladv$ & $0.301$ & $0.75$ & $0.541$ & $1.18$ & $(-0.06,\,+0.25)$ & $(-0.09,\,+0.21)$ \\
all & $\Ladv\Lshd$ & $0.387$ & $0.70$ & $0.644$ & $1.81$ & $(-0.07,\,+0.18)$ & $(-0.10,\,+0.06)$ \\
S2 & $\Ladv$ & $0.186$ & $0.85$ & $0.592$ & $1.45$ & $(-0.20,\,+0.10)$ & $(-0.16,\,+0.11)$ \\
S2 & $\Ladv\Lshd$ & $0.298$ & $0.78$ & $0.609$ & $1.55$ & $(-0.19,\,+0.07)$ & $(-0.15,\,+0.03)$ \\
\end{tabular}
\end{ruledtabular}
\end{table*}

\subsection{The metric if it is not Kerr}
\begin{figure}[t]
\centering
\includegraphics[width=0.85\textwidth]{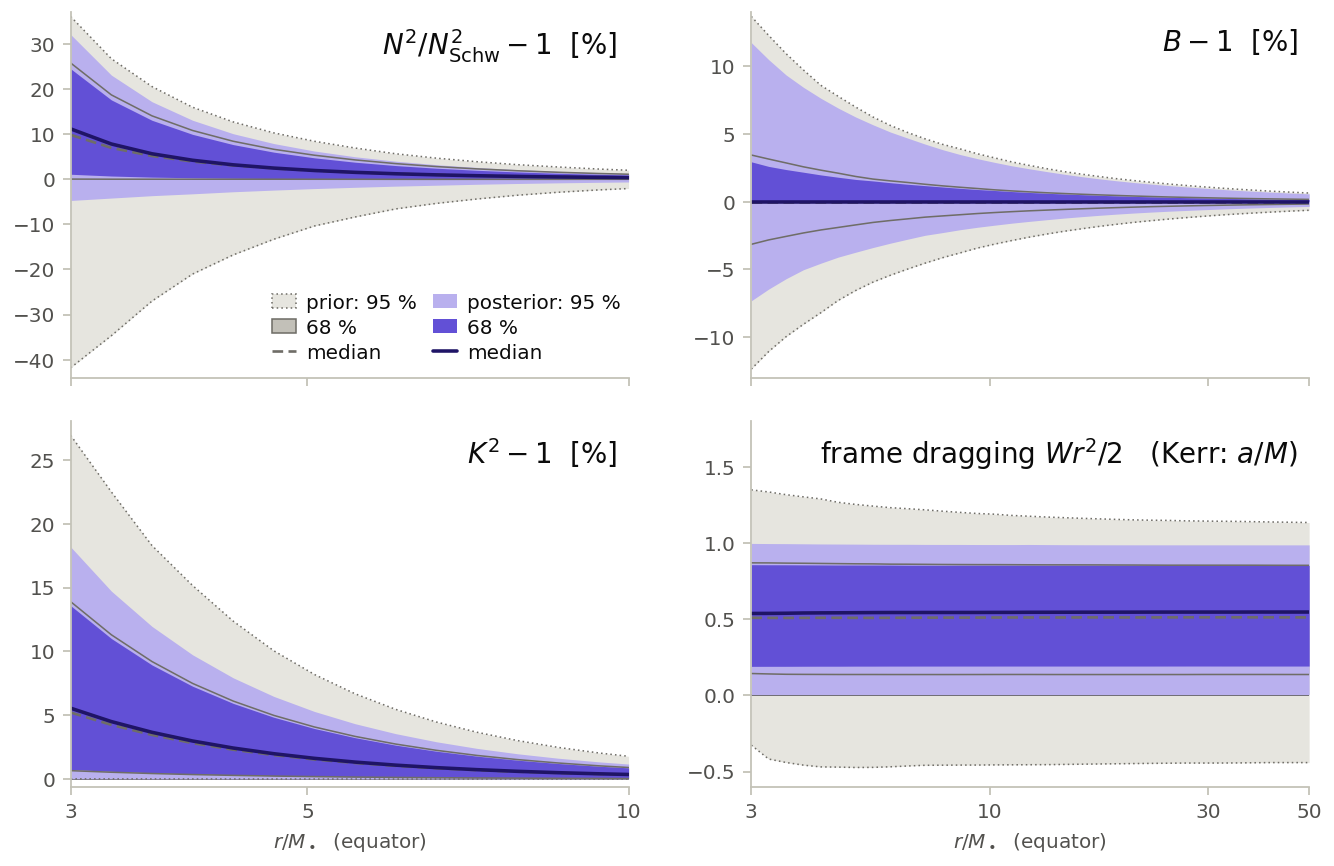}
\caption{The metric on the equator relative to Schwarzschild, for all draws:~the functions of Eq.~(\ref{eq:cl-polar}), with the prior bands also drawn as edges over the posterior.~The panels start at $r=3\Mbh$, outside the horizon of $98\,\%$ of the non-Kerr draws of the prior and of all draws of the posterior, and end where the prior band has fallen to $5$--$7\,\%$ of its width at $3\Mbh$; $W$, which tends to the spin, ends with $B$.~Table~\ref{tab:res-metric} gives the deviations from Kerr up to $100\Mbh$.}
\label{fig:res-equator-schw}
\end{figure}

\begin{figure}[t]
\centering
\includegraphics[width=0.85\textwidth]{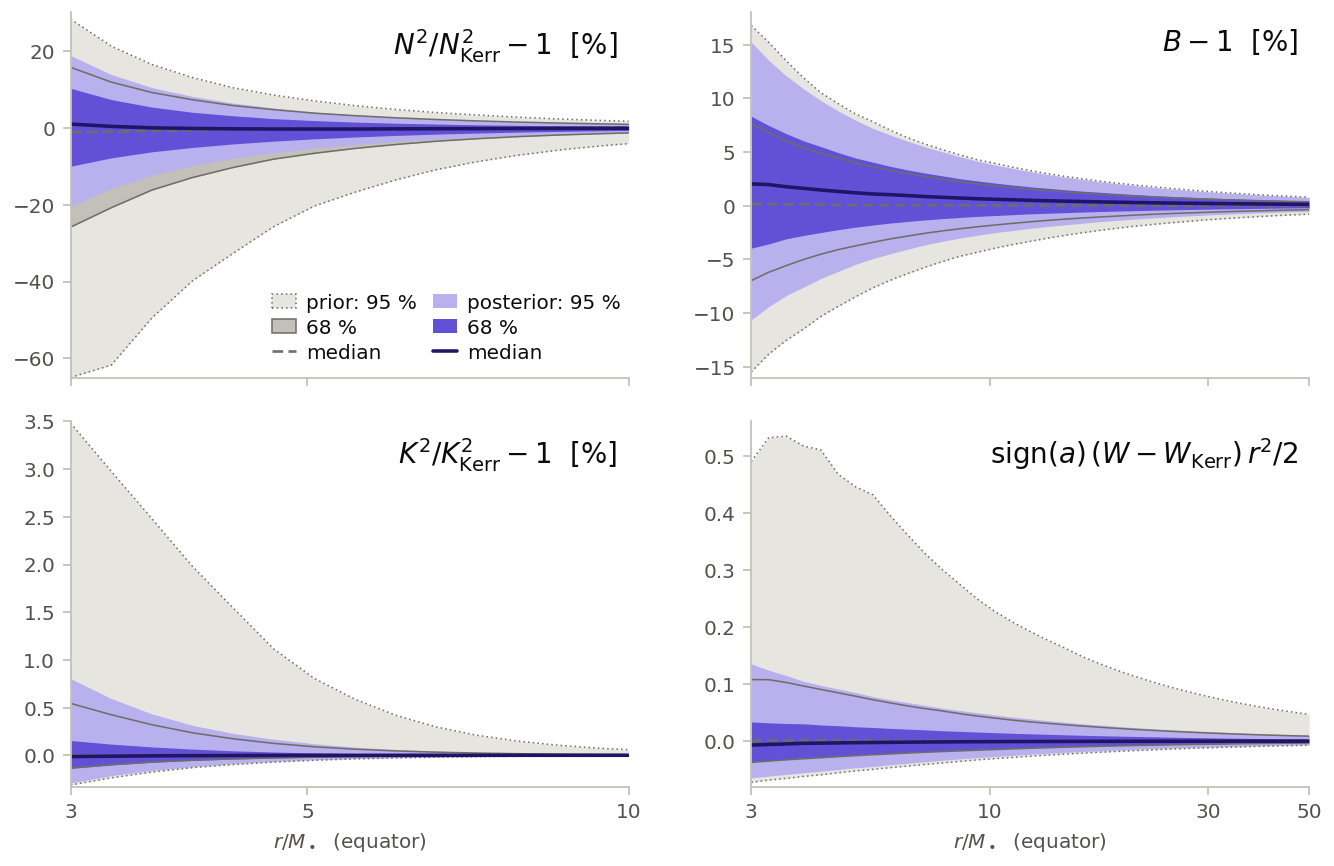}
\caption{The same for the non-Kerr draws alone, each relative to the Kerr metric that has its mass and its spin (the Kerr draws lie on zero); the panel of $W$ shows $\delta a$ of Table~\ref{tab:res-metric}.~Ranges of $r$ as in Fig.~\ref{fig:res-equator-schw}; at their ends the prior bands are at most $10\,\%$ of their width at $3\Mbh$.~For the draws with $|a|>\Mbh$, $5\,\%$ of the non-Kerr posterior, the Kerr line element with this $a$ is the reference all the same.}
\label{fig:res-equator-kerr}
\end{figure}

\begin{figure}[t]
\centering
\includegraphics[width=0.85\textwidth]{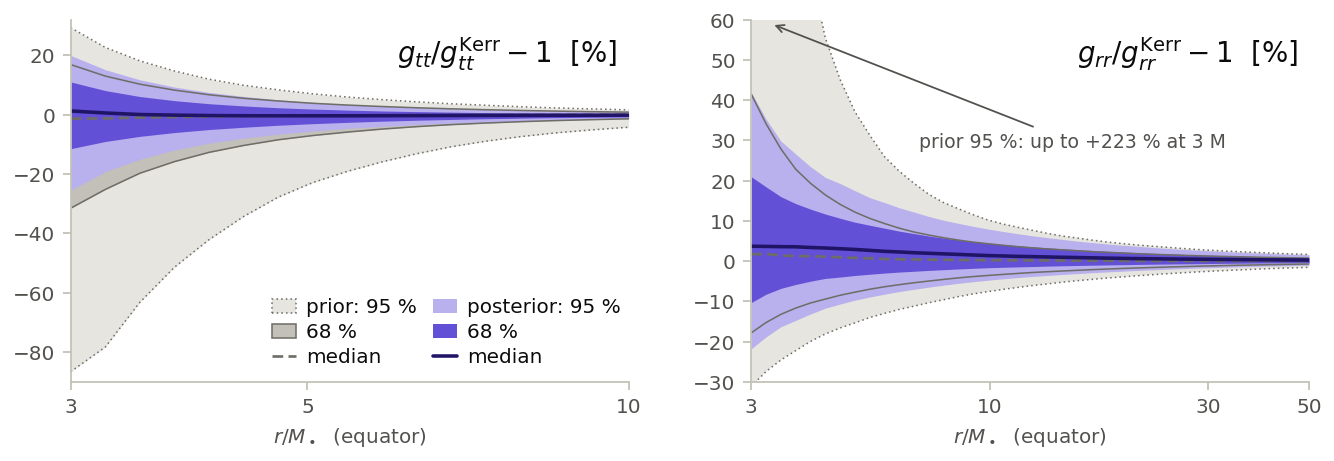}
\caption{The components $g_{tt}$ and $g_{rr}$ of the non-Kerr draws on the equator, each relative to the Kerr metric of the same mass and spin.~$g_{tt}$ combines $N^2$, $W$ and $K^2$, and $g_{rr}$ combines $B$ and $N^2$; on the equator the deviations of $g_{t\varphi}$ and $g_{\varphi\varphi}$ from Kerr are those of $W$ and $K^2$ in Fig.~\ref{fig:res-equator-kerr}.}
\label{fig:res-components}
\end{figure}

Figures~\ref{fig:res-equator-schw} and \ref{fig:res-equator-kerr} show the functions of Eq.~(\ref{eq:cl-polar}) on the equator, relative to Schwarzschild and relative to the Kerr metric of the same mass and spin.~Relative to Schwarzschild (Fig.~\ref{fig:res-equator-schw}), the bands are those of the metric itself, Kerr draws included; those of $N^2$, $W$ and $K^2$ also contain the spread of the draws in spin, which the data hardly constrain, and narrow less than relative to Kerr.~Relative to Kerr every Kerr draw is zero, so Fig.~\ref{fig:res-equator-kerr} and the numbers that follow are for the non-Kerr draws alone:~with probability $0.64$ the deviation is zero, and otherwise it lies in these bands.~For $3\Mbh\le r\le100\Mbh$ the $95\,\%$ band narrows to $0.33$--$0.42$ of its prior width for $N^2$, to $0.25$--$0.36$ for $W$ and to $0.19$--$0.29$ for $K^2$, but that of $B$ only to $0.78$--$0.82$ (Fig.~\ref{fig:res-equator-kerr}); these factors are ratios to the prior width and depend on it (Sec.~\ref{sec:prior-dep}).~The bands of the components are shown in Fig.~\ref{fig:res-components} and Table~\ref{tab:res-metric}: $g_{tt}$ lies within $25\,\%$ of its Kerr value at $3\Mbh$ and within $1.3\,\%$ at $10\Mbh$.~Away from the equator the bands of the components narrow by the same factors as on it, to within $0.04$.

Although $W$ and $K^2$ narrow most, the data constrain mainly $N^2$.~In the non-Kerr part of the prior, $N^2/N^2_{\rm Kerr}-1$ is nearly a function of $\delta$ at $3\Mbh$ and of $f$ at $100\Mbh$:~a quadratic function of $f$ and $\delta$ reproduces $97\,\%$ and $92\,\%$ of its variance there, but only two thirds of that of $W$, half of that of $K^2$ and less than a fifth of that of $B$.~This is as expected:~the size of the shadow of a static metric depends on $g_{tt}$ and $g_{\varphi\varphi}$, not on $g_{rr}$~\cite{EventHorizonTelescope:2020qrl,Broderick:2023jfl}, and the advance on the far field, in which $g_{rr}$ enters only through $\gppn$, which the data hardly constrain (Sec.~\ref{sec:res-other}).~The band of $g_{rr}=S\,B^2/N^2$ therefore narrows through the factor $1/N^2$, strongly near the black hole, where $N^2$ dominates it, and little at $100\Mbh$, where only $B$ does (Fig.~\ref{fig:res-components}, Table~\ref{tab:res-metric}).~The bands of $W$ and $K^2$ narrow mostly through their correlation with $N^2$ in the prior, which removes the upper tail of their skewed prior bands (Fig.~\ref{fig:res-equator-kerr}); how far they narrow therefore depends most on the width of the prior (Sec.~\ref{sec:prior-dep}).

\begin{table}[t]
\caption{$g_{tt}$, $g_{t\varphi}$ and $g_{rr}$ of the non-Kerr draws on the equator, relative to the Kerr metric of the same mass and spin:~central $95\,\%$ ranges in the prior and in the posterior.~For $g_{t\varphi}$ the table gives $\delta a\equiv{\rm sgn}(a)\,[Wr^2/(2\Mbh)-a]$, the change of the spin that gives a Kerr metric the $g_{t\varphi}$ of the draw; it is positive for stronger frame dragging than in Kerr.}
\label{tab:res-metric}
\begin{ruledtabular}
\begin{tabular}{rcccccc}
 & \multicolumn{2}{c}{$g_{tt}/g_{tt}^{\rm Kerr}-1$ [\%]} & \multicolumn{2}{c}{$\delta a/\Mbh$} & \multicolumn{2}{c}{$g_{rr}/g_{rr}^{\rm Kerr}-1$ [\%]} \\
$r/\Mbh$ & prior & posterior & prior & posterior & prior & posterior \\
\hline
$3$   & $(-86,\,+29)$       & $(-25,\,+20)$       & $(-0.07,\,+0.49)$   & $(-0.06,\,+0.14)$   & $(-31,\,+223)$    & $(-22,\,+42)$ \\
$6$   & $(-15,\,+4.9)$      & $(-3.7,\,+2.8)$     & $(-0.05,\,+0.40)$   & $(-0.04,\,+0.07)$   & $(-13,\,+25)$     & $(-8.0,\,+14)$ \\
$10$  & $(-4.2,\,+1.7)$     & $(-1.3,\,+0.9)$     & $(-0.03,\,+0.23)$   & $(-0.03,\,+0.05)$   & $(-7.5,\,+10)$    & $(-4.7,\,+7.9)$ \\
$30$  & $(-0.39,\,+0.19)$   & $(-0.14,\,+0.09)$   & $(-0.012,\,+0.078)$ & $(-0.010,\,+0.017)$ & $(-2.6,\,+2.8)$   & $(-1.7,\,+2.6)$ \\
$100$ & $(-0.033,\,+0.018)$ & $(-0.012,\,+0.008)$ & $(-0.004,\,+0.023)$ & $(-0.003,\,+0.005)$ & $(-0.78,\,+0.80)$ & $(-0.50,\,+0.77)$ \\
\end{tabular}
\end{ruledtabular}
\end{table}

\subsection{Quantities that the data do not measure directly}
\label{sec:res-other}
\begin{figure}[t]
\centering
\includegraphics[width=\textwidth]{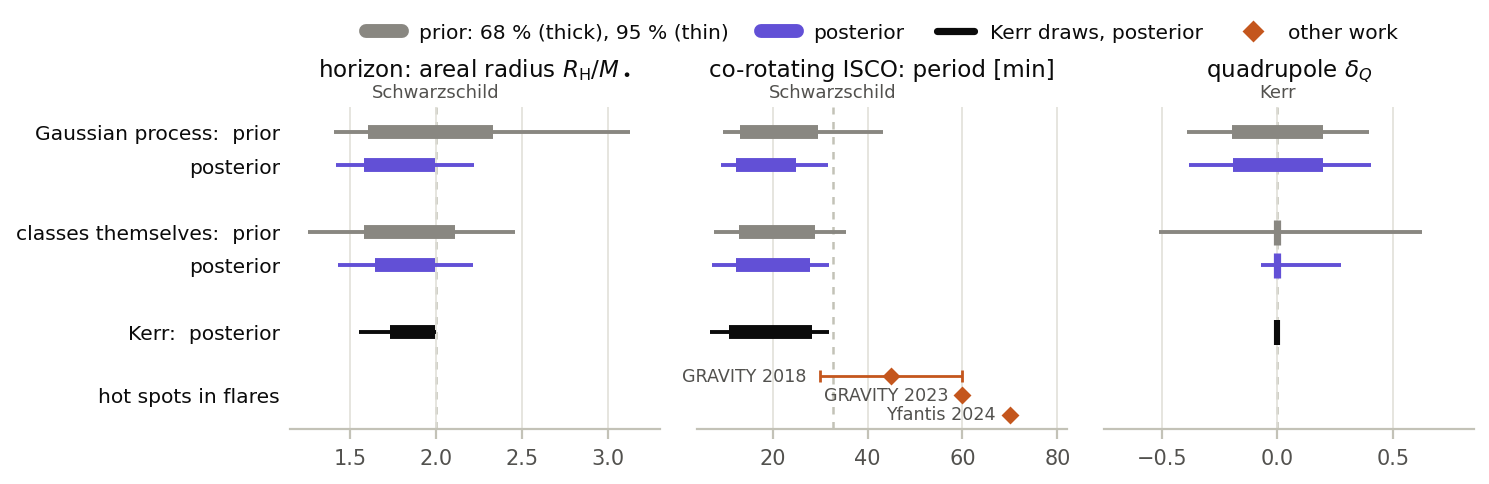}
\caption{Quantities computed from the metric of the draws that neither the advance nor the shadow measures directly.~Gaussian process:~the non-Kerr draws of the paper; classes themselves:~the members of the eight non-Kerr classes (Sec.~\ref{sec:prior-dep}).~ISCO period for $\Mbh=4.30\times10^6\,M_\odot$.~Hot spots:~Refs.~\cite{Abuter:2018uum,GRAVITY:2023avo,Yfantis:2024eab}, with an error only in Ref.~\cite{Abuter:2018uum}.}
\label{fig:res-forest}
\end{figure}

Every draw also gives quantities that neither datum measures (Fig.~\ref{fig:res-forest}):~the data bound the horizon, the innermost stable orbit and $\bppn$, but hardly $\gppn$ and not the quadrupole.~For the non-Kerr draws we give their central $95\,\%$ ranges, so that an upper end is exceeded with probability $0.025$.~They rest on the prior but on no named class, and those of the horizon and of the innermost stable orbit change little with its width (Sec.~\ref{sec:prior-dep}).
\begin{itemize}
\item \emph{Horizon.}~Its areal radius $\sqrt{A_{\rm H}/4\pi}$ lies below $2.22\,\Mbh$ (prior $3.12\,\Mbh$; Kerr at most $2\Mbh$).~The bound comes from the shadow:~$2.26\,\Mbh$ with the shadow alone, $2.82\,\Mbh$ with the advance alone.~For comparison, static, spherically symmetric black holes whose matter satisfies the weak energy condition obey $R_{\rm H}\le2(1+\delta)\Mbh$~\cite{Hod:2026jtr}, which gives $2.19\,\Mbh$ at the $97.5\,\%$ point of $\hat\delta$, and in any case $R_{\rm H}\le2\Mbh$~\cite{Vertogradov:2026lno,Lu:2019zxb}.~Our bound assumes neither the symmetry nor the condition, and it matters for metrics that violate the condition, such as the tidal charge.
\item \emph{Innermost stable circular orbit}, co-rotating.~Its circumferential radius lies below $5.96\,\Mbh$ (prior $7.88\,\Mbh$), and its period for Sgr~A* between $9.0$ and $31.7$~min (prior $9.5$--$43.3$~min; Schwarzschild $32.6$~min).~These upper ends are those of Kerr:~the ranges of the Kerr draws end at $5.92\,\Mbh$ and at $31.9$~min.~The hot spots seen in the flares of Sgr~A*, with periods of $45$ to $70$~min~\cite{Abuter:2018uum,GRAVITY:2023avo,Yfantis:2024eab}, thus orbit outside the co-rotating innermost stable orbit  if they move on circular geodesics and the metric is not Kerr (Fig.~\ref{fig:res-forest}).~This still holds when the prior is given extra freedom on short radial scales as large as the spread of the classes ($\lambda=1$, $\ell=0.1$ in Table~\ref{tab:prior-free}), but not when this freedom is three times as large ($\lambda=3$):~the upper end of the period then reaches $58$~min.
\item \emph{Post-Newtonian parameters.}~The advance fixes $2\gppn-\bppn$ [Eq.~(\ref{eq:adv-f})], and the shadow of a static metric does not depend on $g_{rr}$.~Hence $\bppn-1$, which contains the term $\chi/r^2$ of $-g_{tt}$, narrows from $(-1.71,\,+0.99)$ to $(-0.72,\,+0.64)$, and $\gppn-1$ only from $(-0.39,\,+0.40)$ to $(-0.25,\,+0.39)$.~A fit of the orbits of S2, S38 and S55 gives $\bppn=0.97^{+0.42}_{-0.65}$ and $\gppn=0.81^{+0.46}_{-0.60}$ (central $67\,\%$)~\cite{Gainutdinov:2020bbv};~with S2 alone only a combination of the two is measured, and an independent $\gppn$ requires the deflection of light by Sgr~A*~\cite{Losada:2024wdd}.
\item \emph{Quadrupole.}~$\delta_Q$ enters $g_{tt}$ through the term $\propto a_{20}\cos^2\theta/r^3$, with $a_{20}\propto a^2$; it is uncorrelated with $f$ and $\delta$ in the prior and keeps its range, $(-0.38,\,+0.41)$, whereas with the members of the classes themselves it appears constrained, by the choice of the classes and not by the data (Fig.~\ref{fig:res-forest} and Sec.~\ref{sec:prior-dep}).~Its measurement requires a star or a pulsar much closer than S2~\cite{Will:2007pp,Psaltis:2015uza}.
\end{itemize}

\section{Dependence on the prior}
\label{sec:prior-dep}
The posterior of Sec.~\ref{sec:results} rests on choices made in the prior:~the probability $p$ of Kerr and the law of its spin [Eq.~(\ref{eq:prior-mix})], the classes, the mean and the kernel of the Gaussian process [Eqs.~(\ref{eq:mk-meankernel}) and (\ref{eq:mk-meankerr})], and the Gaussian process itself.~We repeat the weighting with $\Ladv\Lshd$ for variants of the prior, with the same data (Table~\ref{tab:prior-dep}, Fig.~\ref{fig:prior-dep}).~Every variant has the Kerr draws of Sec.~\ref{sec:reweight} and as many non-Kerr draws.

\subsection{Width of the Gaussian process}
The kernel $\bar\Kk$ is multiplied by $s^{2}$, which scales the deviations of the draws from their mean by $s$; the mean is moved onto Kerr again [Eq.~(\ref{eq:mk-meankerr})].~The evidence ratio grows with the width, from $1.27$ for $s=0.5$ to $3.28$ for $s=2$:~a wider prior spends more of its probability on metrics that the data exclude.~This is the dependence stated below Eq.~(\ref{eq:mk-pkerr}), and it is the largest in Table~\ref{tab:prior-dep}.

What the data  measure changes much less (Table~\ref{tab:prior-classes}):~between $s=0.5$ and $s=2$ the prior range of $f$ of the non-Kerr draws grows about twelvefold, the posterior range by less than a half, and the bound on the areal radius of the horizon stays between $2.19$ and $2.28\,\Mbh$, while the upper end of the prior grows from $2.3$ to $11\,\Mbh$; $g_{tt}$ near the black hole and the innermost stable orbit behave alike.

What the data do not measure follows the width (Sec.~\ref{sec:results}):~the ranges of $g_{rr}$, of $\delta a$ and of $\gppn$ grow with it (Table~\ref{tab:prior-classes}).~Since the prior bands grow far more than the posterior ones, the factors by which the bands narrow fall with the width, for $N^2$ from $0.71$ to $0.08$ and for $W$ and $K^2$ from $0.8$ to below $0.01$ (Table~\ref{tab:prior-classes}); those of Sec.~\ref{sec:results} hold for the prior of the paper.~The bounds of Sec.~\ref{sec:res-other} on the horizon and on the innermost stable orbit are thus set mainly by the data, whereas the ranges of $g_{rr}$, of the frame dragging and of $\gppn$ mainly reflect the prior.

The width, however, leaves untouched how tightly the kernel ties one radius to another, a stiffness it inherits from the classes:~the values of $\At_0$ at $3$ and $10\,\Mbh$ (for $r_h=2\,\Mbh$), for instance, are correlated at $0.97$.~To test what rests on it, we add to $\bar\Kk$, for each function $F$, the part $(\lambda s_F)^2\exp[-(\xc-\xc')^2/2\ell^2]$, with $s_F$ the spread of $F$ in the classes; it is correlated with no other function or constant, and beyond the length $\ell$ with no other radius (Table~\ref{tab:prior-free}).~For $\lambda\le3$ the band of $g_{tt}$ widens by less than a half, the bound on the horizon stays below $2.4\,\Mbh$, and draws of these priors taken as the true metric are recovered in at least $92\,\%$ of the cases, against at least $98\,\%$ for draws of the paper, so that these results rest mainly on the data rather than on the stiffness of the kernel.~The innermost stable orbit, which depends on derivatives of $g_{tt}$, is the exception:~freedom over short ranges of the radius ($\ell=0.1$) moves the upper end of its period to $40$~min for $\lambda=1$ and to $58$~min for $\lambda=3$, so that the hot spots of Sec.~\ref{sec:res-other} lie outside it for $\lambda=1$ but not for $\lambda=3$.

\begin{table*}[t]
\caption{Dependence on the prior, for $\Ladv\Lshd$ with all stars:~$Z_{\rm K}/Z_{\rm MK}$ and $P({\rm Kerr}\,|\,{\rm data})$ [Eq.~(\ref{eq:mk-pkerr})], and the central $95\,\%$ ranges of $f-1$ and of $\delta$ averaged over $\mu$, for all draws.~First row:~the prior of the paper (Table~\ref{tab:rew-info}).~``Classes themselves'':~members of the eight non-Kerr classes, without the Gaussian process.~Each variant has $5000$ non-Kerr draws and the $5000$ Kerr draws of the paper; the last two rows keep only those with $a<0.5\,\Mbh$ or $a\ge0.5\,\Mbh$.~Errors from the finite number of draws:~at most $0.04$ in $Z_{\rm K}/Z_{\rm MK}$ ($0.05$ and $0.10$ for the widths $1.5$ and $2$) and $0.006$ in $P$.~Admissible draws of the Gaussian process:~$97\,\%$, $88\,\%$ and $77\,\%$ for $1$, $1.5$ and $2$ times its width.}
\label{tab:prior-dep}
\begin{ruledtabular}
\begin{tabular}{lcccccc}
 & & & \multicolumn{2}{c}{$f-1$} & \multicolumn{2}{c}{$\delta$} \\
Prior & $Z_{\rm K}/Z_{\rm MK}$ & $P({\rm Kerr})$ & prior & posterior & prior & posterior \\
\hline
Secs.~\ref{sec:prior} and \ref{sec:mkgp} & $1.81$ & $0.644$ & $(-0.25,\,+0.41)$ & $(-0.07,\,+0.18)$ & $(-0.15,\,+0.28)$ & $(-0.10,\,+0.06)$ \\
\hline
Width $\times\,0.5$ & $1.27$ & $0.560$ & $(-0.13,\,+0.17)$ & $(-0.07,\,+0.14)$ & $(-0.10,\,+0.10)$ & $(-0.08,\,+0.06)$ \\
Width $\times\,0.75$ & $1.53$ & $0.604$ & $(-0.20,\,+0.28)$ & $(-0.07,\,+0.16)$ & $(-0.13,\,+0.18)$ & $(-0.09,\,+0.07)$ \\
Width $\times\,1.5$ & $2.47$ & $0.712$ & $(-0.44,\,+0.87)$ & $(-0.05,\,+0.19)$ & $(-0.21,\,+0.58)$ & $(-0.12,\,+0.05)$ \\
Width $\times\,2$ & $3.28$ & $0.767$ & $(-0.67,\,+1.53)$ & $(-0.04,\,+0.19)$ & $(-0.26,\,+0.90)$ & $(-0.13,\,+0.04)$ \\
\hline
Without class 2 & $1.86$ & $0.651$ & $(-0.28,\,+0.44)$ & $(-0.07,\,+0.18)$ & $(-0.16,\,+0.30)$ & $(-0.11,\,+0.06)$ \\
Without class 3 & $1.83$ & $0.646$ & $(-0.28,\,+0.43)$ & $(-0.07,\,+0.17)$ & $(-0.16,\,+0.29)$ & $(-0.11,\,+0.06)$ \\
Without class 4 & $1.88$ & $0.652$ & $(-0.27,\,+0.45)$ & $(-0.07,\,+0.18)$ & $(-0.17,\,+0.30)$ & $(-0.11,\,+0.06)$ \\
Without class 5 & $1.88$ & $0.652$ & $(-0.28,\,+0.45)$ & $(-0.07,\,+0.17)$ & $(-0.16,\,+0.30)$ & $(-0.11,\,+0.06)$ \\
Without class 6 & $1.72$ & $0.633$ & $(-0.23,\,+0.38)$ & $(-0.07,\,+0.17)$ & $(-0.15,\,+0.27)$ & $(-0.11,\,+0.06)$ \\
Without class 7 & $1.66$ & $0.625$ & $(-0.28,\,+0.33)$ & $(-0.07,\,+0.18)$ & $(-0.15,\,+0.22)$ & $(-0.10,\,+0.06)$ \\
Without class 8 & $1.89$ & $0.654$ & $(-0.27,\,+0.45)$ & $(-0.07,\,+0.18)$ & $(-0.17,\,+0.32)$ & $(-0.10,\,+0.06)$ \\
Without class 9 & $1.79$ & $0.641$ & $(-0.19,\,+0.36)$ & $(-0.08,\,+0.15)$ & $(-0.15,\,+0.28)$ & $(-0.10,\,+0.07)$ \\
\hline
Mean $\bar\mv$, not $\mv_{\rm K}$ & $1.94$ & $0.660$ & $(-0.31,\,+0.28)$ & $(-0.08,\,+0.16)$ & $(-0.19,\,+0.21)$ & $(-0.11,\,+0.05)$ \\
Classes themselves & $1.43$ & $0.589$ & $(-0.40,\,+0.15)$ & $(-0.05,\,+0.12)$ & $(-0.20,\,+0.11)$ & $(-0.09,\,+0.05)$ \\
\hline
Kerr part, $a<0.5\,\Mbh$ & $1.65$ & $0.622$ & $(-0.25,\,+0.41)$ & $(-0.07,\,+0.18)$ & $(-0.15,\,+0.28)$ & $(-0.10,\,+0.07)$ \\
Kerr part, $a\ge0.5\,\Mbh$ & $1.98$ & $0.665$ & $(-0.25,\,+0.41)$ & $(-0.07,\,+0.18)$ & $(-0.15,\,+0.28)$ & $(-0.10,\,+0.06)$ \\
\end{tabular}
\end{ruledtabular}
\end{table*}

\begin{table*}[t]
\caption{The non-Kerr draws under variants of the prior:~the Gaussian process with its kernel multiplied by $s^2$ ($s=1$:~the prior of the paper), and the members of the classes themselves, without the Gaussian process (Sec.~\ref{sec:prior-dep}).~Central $95\,\%$ ranges in the prior and in the posterior; $g_{tt}$, $g_{rr}$ and $\delta a$ on the equator relative to Kerr, as in Table~\ref{tab:res-metric}; $R_{\rm H}$:~areal radius of the horizon; $R_{\rm ISCO}$:~circumferential radius of the co-rotating innermost stable circular orbit.~Last rows:~median over $3\Mbh\le r\le100\Mbh$ of the ratio of the posterior to the prior width of the $95\,\%$ band on the equator, relative to Kerr.}
\label{tab:prior-classes}
\begin{ruledtabular}
\begin{tabular}{lcccc}
 & $s=0.5$ & $s=1$ & $s=2$ & classes themselves \\
\hline
$f-1$, prior & $(-0.16,\,+0.21)$ & $(-0.31,\,+0.55)$ & $(-0.99,\,+3.17)$ & $(-0.57,\,+0.20)$ \\
\quad posterior & $(-0.09,\,+0.17)$ & $(-0.11,\,+0.22)$ & $(-0.11,\,+0.27)$ & $(-0.08,\,+0.15)$ \\
$\delta$, prior & $(-0.11,\,+0.13)$ & $(-0.18,\,+0.40)$ & $(-0.30,\,+1.29)$ & $(-0.23,\,+0.13)$ \\
\quad posterior & $(-0.09,\,+0.08)$ & $(-0.13,\,+0.09)$ & $(-0.18,\,+0.09)$ & $(-0.12,\,+0.08)$ \\
$g_{tt}/g_{tt}^{\rm Kerr}-1$ at $3\Mbh$ [\%], prior & $(-33,\,+18)$ & $(-86,\,+29)$ & $(-232,\,+50)$ & $(-33,\,+37)$ \\
\quad posterior & $(-21,\,+14)$ & $(-25,\,+20)$ & $(-29,\,+26)$ & $(-23,\,+17)$ \\
$g_{rr}/g_{rr}^{\rm Kerr}-1$ at $10\Mbh$ [\%], prior & $(-3.8,\,+4.3)$ & $(-7.5,\,+10.1)$ & $(-15.5,\,+57.4)$ & $(-11.6,\,+9.8)$ \\
\quad posterior & $(-2.9,\,+4.4)$ & $(-4.7,\,+7.9)$ & $(-7.3,\,+14.7)$ & $(-0.9,\,+9.0)$ \\
$\delta a/\Mbh$ at $10\Mbh$, prior & $(-0.018,\,+0.041)$ & $(-0.031,\,+0.234)$ & $(-0.060,\,+17)$ & $(-0.044,\,+0.045)$ \\
\quad posterior & $(-0.016,\,+0.030)$ & $(-0.028,\,+0.047)$ & $(-0.054,\,+0.076)$ & $(-0.021,\,+0.033)$ \\
$R_{\rm H}/\Mbh$, prior & $(1.61,\,2.34)$ & $(1.41,\,3.12)$ & $(1.17,\,11.1)$ & $(1.26,\,2.46)$ \\
\quad posterior & $(1.61,\,2.19)$ & $(1.42,\,2.22)$ & $(1.26,\,2.28)$ & $(1.43,\,2.21)$ \\
$R_{\rm ISCO}/\Mbh$, prior & $(2.96,\,6.04)$ & $(2.41,\,7.88)$ & $(1.88,\,29.5)$ & $(2.15,\,6.36)$ \\
\quad posterior & $(2.95,\,5.63)$ & $(2.39,\,5.96)$ & $(1.86,\,5.82)$ & $(2.21,\,5.94)$ \\
$\gppn-1$, prior & $(-0.19,\,+0.19)$ & $(-0.39,\,+0.40)$ & $(-1.00,\,+1.03)$ & $(-0.58,\,+0.51)$ \\
\quad posterior & $(-0.15,\,+0.20)$ & $(-0.25,\,+0.39)$ & $(-0.39,\,+0.72)$ & $(0,\,+0.48)$ \\
$\bppn-1$, prior & $(-0.63,\,+0.47)$ & $(-1.71,\,+0.99)$ & $(-8.81,\,+2.91)$ & $(-0.67,\,+1.69)$ \\
\quad posterior & $(-0.50,\,+0.37)$ & $(-0.72,\,+0.64)$ & $(-0.97,\,+1.16)$ & $(-0.42,\,+0.59)$ \\
$\delta_Q$, prior & $(-0.19,\,+0.20)$ & $(-0.39,\,+0.40)$ & $(-0.75,\,+0.80)$ & $(-0.51,\,+0.63)$ \\
\quad posterior & $(-0.20,\,+0.20)$ & $(-0.38,\,+0.41)$ & $(-0.70,\,+0.81)$ & $(-0.07,\,+0.28)$ \\
\hline
narrowing of $N^2$ & $0.71$ & $0.38$ & $0.08$ & $0.37$ \\
narrowing of $B$ & $0.95$ & $0.81$ & $0.56$ & $0.45$ \\
narrowing of $W$ & $0.79$ & $0.29$ & $0.004$ & $0.57$ \\
narrowing of $K^2$ & $0.76$ & $0.21$ & $0.001$ & $0.59$ \\
\end{tabular}
\end{ruledtabular}
\end{table*}

\begin{table*}[t]
\caption{Freedom beyond the classes (Sec.~\ref{sec:prior-dep}):~the non-Kerr draws when the part $(\lambda s_F)^2\exp[-(\xc-\xc')^2/2\ell^2]$ is added to $\bar\Kk$ for each function $F$; first column:~the prior of the paper.~Central $95\,\%$ ranges in the prior and in the posterior, as in Table~\ref{tab:prior-classes}; period of the co-rotating innermost stable orbit, taken as the orbit outside of which all circular orbits are stable, for $\Mbh=4.30\times10^6\,M_\odot$.~Last rows:~evidence ratio, and the share of about $300$ draws of each prior that, taken as the true metric with their own $f$ and $\delta$ as the data and the present errors, have $g_{tt}$ at $3$, $6$, $10$, $30$ and $100\,\Mbh$ and $R_{\rm H}$ inside the central $95\,\%$ ranges of the posterior obtained with the prior of the paper (lowest and highest share among these quantities).}
\label{tab:prior-free}
\begin{ruledtabular}
\begin{tabular}{lccccc}
$(\lambda,\,\ell)$ & paper & $(1,\,0.1)$ & $(3,\,0.5)$ & $(3,\,0.1)$ & $(10,\,0.1)$ \\
\hline
$g_{tt}/g_{tt}^{\rm Kerr}-1$ at $3\Mbh$ [\%], prior & $(-86,\,+29)$ & $(-86,\,+31)$ & $(-92,\,+39)$ & $(-95,\,+38)$ & $(-101,\,+85)$ \\
\quad posterior & $(-25,\,+20)$ & $(-28,\,+21)$ & $(-26,\,+27)$ & $(-36,\,+27)$ & $(-88,\,+52)$ \\
$g_{tt}/g_{tt}^{\rm Kerr}-1$ at $10\Mbh$ [\%], prior & $(-4.2,\,+1.7)$ & $(-3.9,\,+1.7)$ & $(-4.5,\,+1.9)$ & $(-4.5,\,+2.0)$ & $(-6.1,\,+3.4)$ \\
\quad posterior & $(-1.3,\,+0.9)$ & $(-1.3,\,+0.8)$ & $(-1.4,\,+1.0)$ & $(-1.7,\,+1.0)$ & $(-4.5,\,+2.5)$ \\
$R_{\rm H}/\Mbh$, prior & $(1.41,\,3.12)$ & $(1.41,\,3.09)$ & $(1.41,\,3.14)$ & $(1.43,\,3.14)$ & $(1.44,\,3.24)$ \\
\quad posterior & $(1.42,\,2.22)$ & $(1.42,\,2.26)$ & $(1.42,\,2.34)$ & $(1.47,\,2.36)$ & $(1.58,\,2.71)$ \\
period of the ISCO [min], prior & $(9.5,\,43.3)$ & $(12.3,\,54.8)$ & $(8.9,\,50.9)$ & $(16.6,\,77.5)$ & $(25.0,\,229)$ \\
\quad posterior & $(9.0,\,31.7)$ & $(11.9,\,39.9)$ & $(8.4,\,32.7)$ & $(16.1,\,57.7)$ & $(26.3,\,164)$ \\
\hline
$Z_{\rm K}/Z_{\rm MK}$ & $1.81$ & $1.83$ & $1.89$ & $1.72$ & $2.38$ \\
recovered truths [\%] & $98$--$100$ & $99$--$100$ & $93$--$99$ & $92$--$100$ & $40$--$84$ \\
\end{tabular}
\end{ruledtabular}
\end{table*}

\subsection{Classes, mean and Kerr part}
\begin{figure}[t]
\centering
\includegraphics[width=0.95\textwidth]{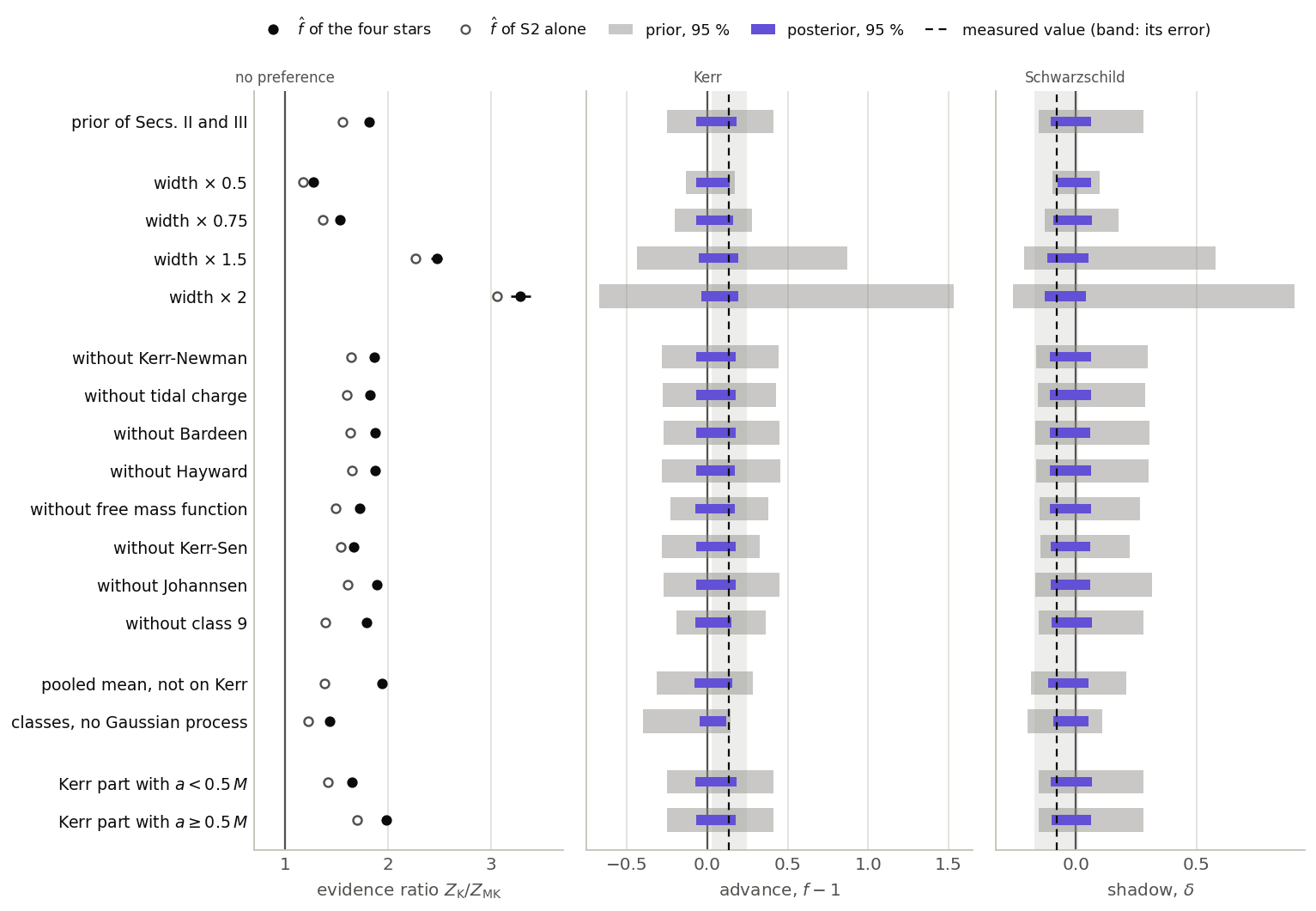}
\caption{The variants of the prior of Table~\ref{tab:prior-dep}.~Left:~evidence ratio $Z_{\rm K}/Z_{\rm MK}$ with $\hat f$ of the four stars (filled, with its error) and of S2 alone (open).~Middle and right:~central $95\,\%$ ranges of $f-1$ and of $\delta$ averaged over $\mu$ in the prior (grey) and in the posterior (violet); dashed line and band:~measured value and its error (Table~\ref{tab:data}).}
\label{fig:prior-dep}
\end{figure}

The Gaussian process is built from seven classes, with each of the eight left out in turn  (Table~\ref{tab:prior-dep}, Fig.~\ref{fig:prior-dep}).~$Z_{\rm K}/Z_{\rm MK}$ stays between $1.66$ and $1.89$ and $P({\rm Kerr}\,|\,{\rm data})$ between $0.62$ and $0.65$:~no single class carries the result.~With the pooled mean $\bar\mv$ in the place of $\mv_{\rm K}$ the evidence ratio is $1.94$.~In all these variants the factor by which the band of $N^2$ narrows stays between $0.34$ and $0.43$ (not shown), against $0.38$ for the prior of the paper.

With the spin of the Kerr part restricted to $a<0.5\,\Mbh$ the evidence ratio is $1.65$, with $a\ge0.5\,\Mbh$ it is $1.98$:~the shadow of a Kerr black hole shrinks with its spin, towards the measured value.~None of these choices changes the evidence ratio by more than $10\,\%$, far less than the width of the Gaussian process does.~For another prior probability of Kerr, Eq.~(\ref{eq:mk-pkerr}) with the same evidences gives $P({\rm Kerr}\,|\,{\rm data})=0.17$ for $p=0.1$ and $0.94$ for $p=0.9$.

\subsection{The classes themselves}
The non-Kerr part of the prior is replaced by the members of the classes themselves, $625$ from each (Table~\ref{tab:prior-dep}).~The evidence ratio is then $1.43$ and $P({\rm Kerr}\,|\,{\rm data})=0.59$:~the preference for Kerr does not come from the Gaussian process, which strengthens it, since its prior ranges of $f$ and $\delta$ are wider (Table~\ref{tab:prior-classes}).~Only the three classes whose members have the far field of Kerr, $f=1$, remain as probable as Kerr:~their evidence relative to that of Kerr is $1.12$ (Bardeen), $1.04$ (Hayward) and $0.96$ (class 8 as it enters, Sec.~\ref{sec:cl-common}), whereas the others, whose members change the advance, reach only $0.71$ (Kerr--Newman), $0.68$ (tidal charge), $0.41$ (Kerr--Sen), $0.35$ (class 9) and $0.30$ (free mass function), with errors of at most $0.03$ (not shown).

Restricted to one class, the weighting gives the bound that an analysis of that class alone would quote (Sec.~\ref{sec:intro}).~For Kerr--Newman the shadow excludes only charges close to the extremal one, $q<0.86\,\Mbh$ ($95\,\%$) against $0.90\,\Mbh$ in the prior, in line with $\bar q\le0.84$ for the Reissner--Nordstr\"om metric~\cite{EventHorizonTelescope:2022xqj} and $q\lesssim0.95\,\Mbh$ at $2\sigma$~\cite{Vagnozzi:2022moj}; the advance gives $q<0.70\,\Mbh$, because a charge lowers $f$ while $\hat f>1$.~For the tidal charge the shadow gives $\beta_t>-0.85$.

The classes themselves, however, also constrain quantities that the data do not measure (Table~\ref{tab:prior-classes} and Fig.~\ref{fig:res-forest}).~Seven of the eight have $\gppn=1$ and $\delta_Q=0$; only class 9 varies them, and its low evidence lowers its share of the non-Kerr members from $12.5\,\%$ to $6\,\%$, while within the class the range of $\delta_Q$ hardly changes.~The $95\,\%$ range of $\delta_Q$ of all non-Kerr members therefore shrinks from $(-0.51,\,+0.63)$ to $(-0.07,\,+0.28)$, and that of $\gppn-1$ is cut at zero.~These constraints follow from the assumption that the metric belongs to one of the classes, not from the data.~The same holds for $B$, and with it $g_{rr}$:~the band of $B$ narrows to $0.45$ of its prior width with the classes against $0.81$ with the Gaussian process (Table~\ref{tab:prior-classes}).~The Gaussian process keeps only the covariance of the classes:~in it $\delta_Q$ is uncorrelated with $f$ and $\delta$ and keeps its range.~Correlations of a parametrisation that the data do not support tighten the inferred equation of state of neutron stars in the same way~\cite{Legred:2022pyp}.~The bounds on the horizon and on the innermost stable orbit, in contrast, are nearly the same in both.

\section{Sensitivity and forecast}
\label{sec:sensitivity}
\begin{figure}[t]
\centering
\includegraphics[width=0.85\textwidth]{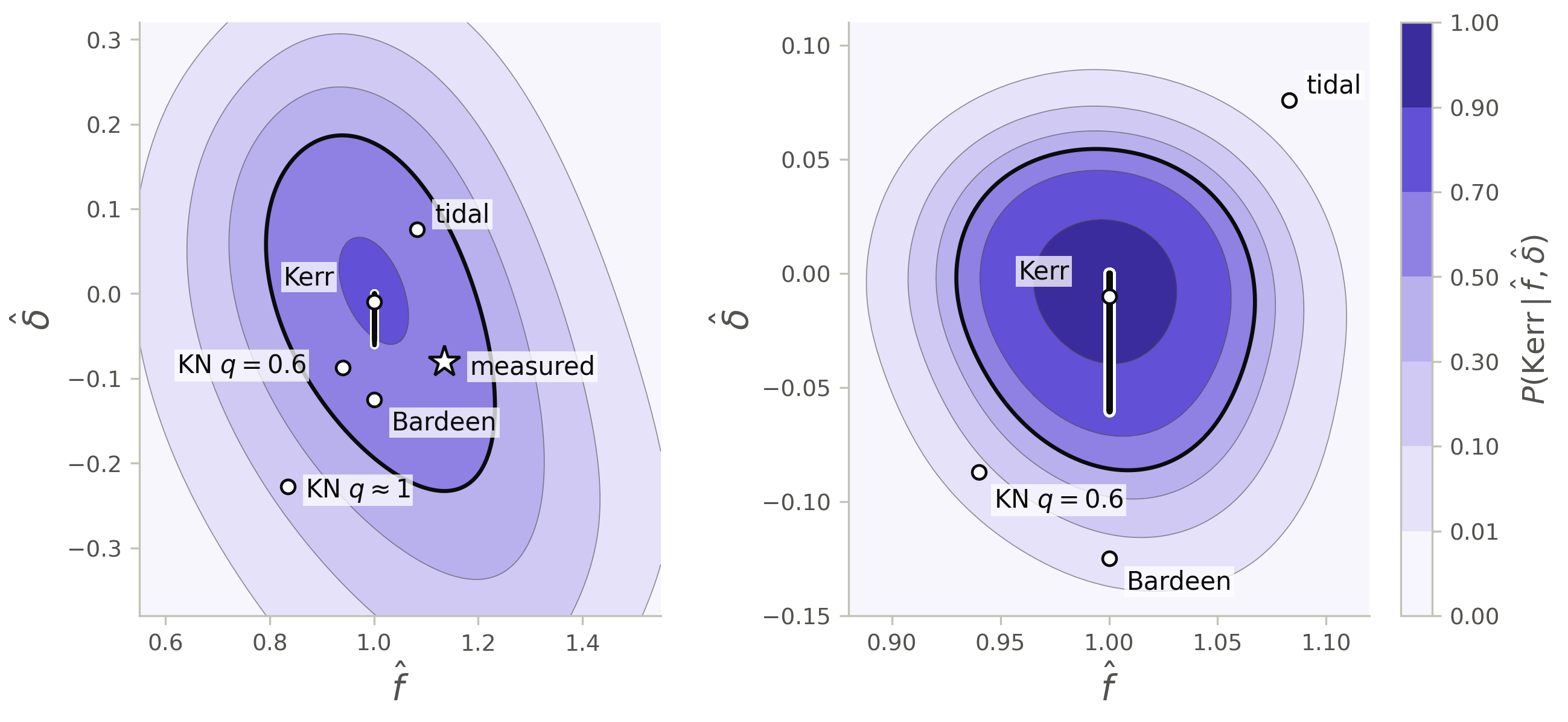}
\caption{$P({\rm Kerr}\,|\,{\rm data})$ if the measured values were $\hat f$ and $\hat\delta$.~Left:~present errors ($\sigma_f=0.11$, $\sigma_\delta=0.09$).~Right:~errors four times smaller, shown only around Kerr; the near-extremal Kerr--Newman black hole lies outside this range, at $P({\rm Kerr}\,|\,{\rm data})<10^{-3}$, and the measured values appear only in the left panel, which has their errors.~Bold line:~the prior value $0.50$, inside which the data favour Kerr.~Black bar:~the Kerr draws, all at $f=1$.~Circles:~$f$ and $\delta$ averaged over $\mu$ of Kerr with $a=0.5\,\Mbh$ and of four members of the classes (Kerr--Newman with $q=0.6\,\Mbh$ and close to extremal, tidal charge $\beta_t=-0.5$, Bardeen); star:~the measured values (Table~\ref{tab:data}).}
\label{fig:validation}
\end{figure}

The present data cannot distinguish Kerr from a metric that deviates moderately from it.~Both enter the weighting only through $f$ and $\delta$, so that we treat every point of the $(f,\delta)$ plane as a possible measurement, with the present errors and with errors four times smaller, and repeat the weighting for each (Fig.~\ref{fig:validation}).~With the present errors, no measurement on the plane gives more than $P({\rm Kerr}\,|\,{\rm data})=0.72$, because many non-Kerr draws predict the same $f$ and $\delta$.~Members of the classes with a moderate charge, a tidal charge or a regular core receive almost the same probability as the measured values (circles in Fig.~\ref{fig:validation}); only a strong deviation, such as a Kerr--Newman black hole close to extremal, is recognised.~Hence $P({\rm Kerr}\,|\,{\rm data})=0.64$ means that the data show no large deviation from Kerr, not that they confirm Kerr; that it exceeds $0.50$ at all follows from the concentration of the Kerr draws at $f=1$ against the spread of the non-Kerr draws, and depends on the width of the prior (Sec.~\ref{sec:prior-dep}).~With errors four times smaller, the moderate deviations would be recognised (right panel of Fig.~\ref{fig:validation}).

A known metric that is none of the draws is recovered:~taking members of the classes as the true metric and their $f$ and $\delta$ as the data, the true $g_{tt}$ on the equator at $r=3\Mbh$ and $10\Mbh$ lies in the $95\,\%$ band of the posterior in every case, with the present errors and with errors two and four times smaller.

More precise data would decide, and could decide against Kerr.~For the advance alone, Ref.~\cite{GRAVITY:2024tth} projects $\sigma_f\simeq0.08$ until the pericentre of S2 in 2034 and $0.017$ in 2040 (its Fig.~A.1); with $\hat f=1$ and the present shadow, the evidence ratio would then be $2.5$ and $9.9$, and strong evidence, above $20$~\cite{Kass:1995loi}, would require $\sigma_f\simeq0.008$.~If instead the present central values held with both errors halved, the evidence ratio would fall to $0.5$, two to one against Kerr.

\section{Conclusion}
\label{sec:conclusion}
We have tested the Kerr metric of Sgr~A* against alternatives that are not confined to named classes:~a Gaussian process built from eight classes of non-Kerr black holes, whose draws are weighted with the advance of the pericentre of the stars and the size of the shadow.~The data raise the probability of Kerr from $0.50$ to $0.64$, an evidence ratio of $1.8$.~This preference is weak, and with the present errors it could not be strong:~even data exactly at the values of Kerr would give $0.72$, and data from a black hole with a moderate charge, a tidal charge or a regular core about as much as the measured values (Sec.~\ref{sec:sensitivity}).~The data thus show no large deviation from Kerr, but they do not confirm it, in agreement with comparisons of named solutions~\cite{Navarrete:2026zyu,Bambhaniya:2026slo}.~Part of the preference comes from combining the two data:~among the non-Kerr metrics of the prior a larger advance goes with a larger shadow, whereas the measured advance is larger and the measured shadow smaller than for Schwarzschild.

If the metric is not Kerr, the two data constrain mainly the function $N^2$, and through it $g_{tt}$ at all radii and $g_{rr}$ near the black hole:~on the equator $g_{tt}$ lies within $25\,\%$ of that of the Kerr metric of the same mass and spin at $3\Mbh$ and within $1.3\,\%$ at $10\Mbh$ (Table~\ref{tab:res-metric}).~Without assuming a class, the posterior also bounds quantities that neither datum measures (Fig.~\ref{fig:res-forest}).~The areal radius of the horizon lies below $2.2\,\Mbh$; the bound comes from the shadow and agrees with the analytic one for static, spherically symmetric black holes whose matter satisfies the weak energy condition~\cite{Hod:2026jtr}, without assuming either.~The period of the co-rotating innermost stable orbit lies below $32$~min, as for a Kerr black hole, so that the hot spots seen in the flares of Sgr~A* orbit outside it whether or not the metric is Kerr.~$\bppn$ narrows, since the advance fixes $2\gppn-\bppn$, whereas $\gppn$ narrows little and the quadrupole not at all.~When members of the classes, which are not among the draws, are taken as the true metric, the posterior contains their $g_{tt}$ (Sec.~\ref{sec:sensitivity}).

What the data measure is robust against the prior; what they do not measure follows it.~The evidence ratio depends mainly on the width of the Gaussian process, from $1.3$ to $3.3$ when the width is halved or doubled, since a wider prior spends more of its probability on metrics that the data exclude; leaving out a class or changing the mean or the law of the spin moves it by less than $10\,\%$ (Sec.~\ref{sec:prior-dep}).~The bounds on the horizon and on the innermost stable orbit and the band of $g_{tt}$ near the black hole change little with the width, whereas the ranges of $g_{rr}$, of the frame dragging and of $\gppn$ follow it.~The bounds and the band also change little when freedom beyond the classes, up to three times their spread, is added to the kernel; for the innermost stable orbit this holds only if the added freedom varies smoothly with the radius (Table~\ref{tab:prior-free}).~Restricted to the classes themselves, the weighting reproduces what analyses of single classes find:~the classes whose members change the advance, such as charged black holes, become less probable than Kerr without being excluded, regular black holes and the deformations of class 8, whose far field is that of Kerr, remain as probable, and for Kerr--Newman the shadow excludes only charges close to the extremal one, in line with Ref.~\cite{EventHorizonTelescope:2022xqj}.~But the classes also constrain what the data do not measure:~the quadrupole and $\gppn$ appear constrained only because seven of the eight classes fix them, whereas in the Gaussian process, which keeps only the covariance of the classes, the quadrupole keeps its prior range.~A bound obtained within one class therefore mixes what the data say with what the class assumes.

The draws are computed once, so that further or more precise data enter through a new weighting alone.~Errors about four times smaller than the present ones would distinguish moderate deviations from Kerr (Sec.~\ref{sec:sensitivity}).~With the errors that Ref.~\cite{GRAVITY:2024tth} projects for the advance in 2040, data centred on Kerr would raise the evidence ratio to about $10$; if instead the present central values held with both errors halved, it would fall to $0.5$, against Kerr.~The redshifts of the stars are the next data to add:~their leading term is common to all metrics of the same mass, and they will weight the draws once they resolve about $1$~km\,s$^{-1}$ at the pericentre of S2, or for a star that passes several times closer (Sec.~\ref{sec:dat-z}).

\begin{acknowledgments}
The authors thank Evgeny Epelbaum for his comments on the manuscript and are grateful to Jambul Gegelia for insightful discussions during the initial stages of this project.
\end{acknowledgments}

\section*{Research Data and Code Access}
All code, data and analysis scripts needed to reproduce the results of this work are publicly available at Ref.~\cite{Alharazin:2026code}.~The initial version of the code was written using Claude (Fable 5.2).~H.A. and J.~Yu.~P. subsequently reviewed and revised the code, producing the final version used to obtain all the results presented in this paper.

\appendix
\section{Far field of a draw and the advance of the pericentre}
\label{ap:advance}
In the coordinates of Eq.~(\ref{eq:cl-krz}), and without the spin and the quadrupole, which are neglected at these radii,
\be
-g_{tt}=1-\frac{2\Mbh}{r}+2\,(\bppn-\gppn)\,\frac{\Mbh^{2}}{r^{2}}+\mathcal O(r^{-3})\,,\qquad
g_{rr}=1+2\,\gppn\,\frac{\Mbh}{r}+\mathcal O(r^{-2})\,,
\label{eq:adv-far}
\ee
with the two Eddington--Robertson parameters~\cite{Will:2014kxa} of Eq.~(\ref{eq:adv-ppn}).~This follows from Eqs.~(\ref{eq:cl-A0}), (\ref{eq:cl-tilde}) and (\ref{eq:cl-polar}) for $u=\rh/r\to0$:
\be
N^2=1-(1+\varepsilon_0)\,u+(a_{00}+k_{00})\,u^2+\mathcal O(u^3)\,,\qquad
K^2=1+k_{00}\,u^2+\mathcal O(u^3)\,,\qquad
B=1+b_{00}\,u+\mathcal O(u^2)\,,
\label{eq:adv-exp}
\ee
with $W=\mathcal O(u^2)$ and $S=1+\mathcal O(u^2)$, so that $-g_{tt}=N^2/K^2=1-(1+\varepsilon_0)\,u+a_{00}\,u^2$ and $g_{rr}=SB^2/N^2=1+(1+\varepsilon_0+2b_{00})\,u$ to the orders shown; with $\rh=2\Mbh/(1+\varepsilon_0)$ (Sec.~\ref{sec:cl-common}) these are Eqs.~(\ref{eq:adv-far}) and (\ref{eq:adv-ppn}).~The functions of the draw, and its constants $w_{00}$ and $\delta_Q$, enter only at higher orders in $u$.~In the isotropic radius $\bar r$, $r=\bar r\,(1+\gppn\Mbh/\bar r)$, Eq.~(\ref{eq:adv-far}) is the Eddington--Robertson form $-g_{tt}=1-2\Mbh/\bar r+2\bppn\Mbh^2/\bar r^2$, $g_{ij}=(1+2\gppn\Mbh/\bar r)\,\delta_{ij}$~\cite{Will:2014kxa}.

A test body in this field has, to first post-Newtonian order, the acceleration~\cite{Will:2014kxa}
\be
\frac{d^2\vec x}{dt^2}=-\frac{\Mbh}{\bar r^{2}}\,\hat r
+\frac{\Mbh}{\bar r^{2}}\left\{\left[2\,(\gppn+\bppn)\,\frac{\Mbh}{\bar r}-\gppn\,|\vec v|^{2}\right]\hat r+2\,(1+\gppn)\,(\hat r\cdot\vec v)\,\vec v\right\}\,,
\label{eq:adv-eom}
\ee
with $\vec x$ its position in the isotropic coordinates, $\bar r=|\vec x|$, $\hat r=\vec x/\bar r$ and $\vec v=d\vec x/dt$.~The first term is Newton's; the second changes the orbit periodically and, per revolution, turns it by the $\Delta\omega$ of Eq.~(\ref{eq:adv-f}), leaving $a_s$ and $e_s$ as they are~\cite{Will:2014kxa}.

The orbit model of Refs.~\cite{GRAVITY:2020gka,GRAVITY:2024tth} is Eq.~(\ref{eq:adv-eom}) with $\gppn=\bppn=1$ and with its second term multiplied by $f_{\rm SP}$; its advance is $f_{\rm SP}$ times the Schwarzschild value.~The second term of a draw with $\gppn,\bppn\neq1$ is not a multiple of that of Schwarzschild.~The two agree in the advance, for $f_{\rm SP}=f(\vphi)$, and differ in the terms that are periodic along the orbit.~Identifying $f_{\rm SP}$ with $f$ neglects this difference.

With $p_s\equiv a_s(1-e_s^2)$, which for S2 is $5\times10^{3}\,\Mbh$, frame dragging changes the advance by at most $2\,(a/\Mbh)\,(\Mbh/p_s)^{1/2}$ of its Schwarzschild value, i.e.~by $3\,\%$ for S2 and $a=\Mbh$, and the quadrupole and the second post-Newtonian order by a fraction of order $\Mbh/p_s$.~Both are below $\sigma_f/\hat f\simeq10\,\%$.~An extended mass inside the orbits would turn the pericentre backwards; it is not part of a draw, and $\hat f$ is fitted without one~\cite{GRAVITY:2024tth}, so that the two describe the same situation.~With an extended mass, the $f$ of the metric would lie above $\hat f$:~in mock data of Ref.~\cite{GRAVITY:2024tth}, $10^3\,M_\odot$ inside the orbit of S2, close to the bound of about $1200\,M_\odot$ found there with $f_{\rm SP}=1$, lower the fitted $f_{\rm SP}$ by about $0.06$, half of $\sigma_f$.

\section{Computation of the shadow}
\label{ap:shadow}
A light ray with wave covector $k_\mu$ is a solution of
\be
\frac{dx^\mu}{d\lambda}=g^{\mu\nu}k_\nu\,,\qquad
\frac{dk_\mu}{d\lambda}=-\frac12\,\partial_\mu g^{\alpha\beta}\,k_\alpha k_\beta\,,\qquad
g^{\mu\nu}k_\mu k_\nu=0\,.
\label{eq:rays}
\ee
The metric of a draw depends on neither $t$ nor $\varphi$, so a ray has the conserved energy $E=-k_t$ and the conserved angular momentum $k_\varphi$ about the symmetry axis.~We set $E=1$, as allowed by the invariance of Eq.~(\ref{eq:rays}) under a common rescaling of $k_\mu$ and $1/\lambda$, measure lengths in units of $\rh$ and write $\ell\equiv k_\varphi/\rh$.~In the coordinates $(\xc,\theta)$ of the draw, with $p_\xc$ and $p_\theta$ the momenta conjugate to them, the last condition of Eq.~(\ref{eq:rays}) reads, with the inverse of the metric of Eq.~(\ref{eq:cl-krz}),
\be
\mathcal H_\xc\,p_\xc^{2}+\mathcal H_\theta\,p_\theta^{2}+\mathcal H_0=0\,,\qquad
\mathcal H_\xc=\frac{N^2u^4}{S\,B^2}\,,\quad
\mathcal H_\theta=\frac{u^2}{S}\,,\quad
\mathcal H_0=-\frac{\big(K^2-\ell\,u\,W\big)^2}{K^2N^2}+\frac{\ell^2u^2}{K^2\sin^2\theta}\,,
\label{eq:sh-ham}
\ee
where $u=1-\xc$ and $N^2$, $B$, $W$, $K^2$ and $S$ are the functions of $(\xc,\theta)$ of Eq.~(\ref{eq:cl-polar}).~The ray equations~(\ref{eq:rays}) become
\be
\frac{d\xc}{d\lambda}=\mathcal H_\xc\,p_\xc\,,\qquad
\frac{d\theta}{d\lambda}=\mathcal H_\theta\,p_\theta\,,\qquad
\frac{dp_\xc}{d\lambda}=-\frac12\,\frac{\partial}{\partial\xc}\Big(\mathcal H_\xc\,p_\xc^{2}+\mathcal H_\theta\,p_\theta^{2}+\mathcal H_0\Big)\,,\qquad
\frac{dp_\theta}{d\lambda}=-\frac12\,\frac{\partial}{\partial\theta}\Big(\mathcal H_\xc\,p_\xc^{2}+\mathcal H_\theta\,p_\theta^{2}+\mathcal H_0\Big)\,.
\label{eq:sh-rays}
\ee
The seven coefficients $A_0,\dots,K_2$ of Eq.~(\ref{eq:cl-polar}) and their derivatives with respect to $\xc$ are those of the draw, tabulated at 513 equidistant values of $\xc$ and interpolated with cubic Hermite polynomials.~The equations are integrated with a fourth-order Runge--Kutta scheme in the variable $\tau$, with $d\lambda/d\tau=(N^2/u)\,\min[1,\max(0.05,2|\sin\theta|)]$, in steps $\Delta\tau=0.05$:~the steps are uniform in $\ln r$ far from the black hole, remain finite at the horizon and shorten near the axis, where $\ell^2/\sin^2\theta$ is evaluated with $\sin\theta\ge10^{-3}$.

The observer is at $r_{\rm obs}=10^{4}\,\Mbh$ and at the polar angle $i$.~A ray that arrives at the image position $(\alpha,\beta)$, in units of $\Mbh$, with $\alpha$ along the projection of the equatorial plane and $\beta$ along that of the axis, has $k_\varphi=-\alpha\sin i$ and $k_\theta=\beta$~\cite{Bardeen:1973}, and $p_\xc$ from Eq.~(\ref{eq:sh-ham}).~It is followed backwards until $\xc<0.005$, in which case it comes from the horizon, or until it moves outwards beyond $r=50\,\Mbh$, in which case it comes from infinity.~If a ray has done neither after $\tau=200$, it circles the black hole and lies on the critical curve to far below the resolution; it is counted with the first kind.

The image is symmetric under $\beta\to-\beta$ for classes 1--7, in which a ray has a fourth constant of motion, and for the other draws to within $0.007$ in $\delta$ (checked for 60 draws by tracing both halves); we trace the half $\beta\ge0$.~The two points of the critical curve on the $\alpha$ axis give its centre, $(\alpha_c,0)$.~Its radius $r_{\rm sh}(\psi)$ from the centre is then found along the seven directions $\psi=k\pi/6$, $k=0,\dots,6$, by 12 bisections between $r_{\rm sh}=0$ and $r_{\rm sh}=24$, i.e.~to $0.006$, and $\langle r_{\rm sh}\rangle_\psi$ is the mean of $r_{\rm sh}$ over $\psi$ by the trapezoidal rule.~A draw for which a ray at $r_{\rm sh}=24$ still comes from the horizon has no critical curve within this radius and is given $\Lshd=0$; this happens for one of the $10^{4}$ draws, a non-Kerr one.

For a Kerr metric the critical curve is known in closed form~\cite{Bardeen:1973}.~It is the image of the light rays that circle the black hole at a constant radius $r_p$,
\be
\begin{aligned}
\xi&=-\frac{r_p^{3}-3\Mbh r_p^{2}+a^{2}r_p+a^{2}\Mbh}{a\,(r_p-\Mbh)}\,,\qquad&
\eta&=-\frac{r_p^{3}\,\big(r_p^{3}-6\Mbh r_p^{2}+9\Mbh^{2}r_p-4a^{2}\Mbh\big)}{a^{2}\,(r_p-\Mbh)^{2}}\,,\\
\alpha&=-\frac{\xi}{\sin i}\,,\qquad&
\beta^{2}&=\eta+a^{2}\cos^{2}i-\xi^{2}\cot^{2}i\,,
\end{aligned}
\label{eq:sh-kerr}
\ee
for all $r_p$ with $\beta^2\ge0$; $r_{\rm sh}(\psi)$ and $\langle r_{\rm sh}\rangle_\psi$ are formed from this curve as above.

$\delta(\vphi,\mu)$ is computed at the three values $\mu=\tfrac12-\tfrac{\sqrt{15}}{10}$, $\tfrac12$ and $\tfrac12+\tfrac{\sqrt{15}}{10}$, i.e.~$i=83.5^\circ$, $60.0^\circ$ and $27.5^\circ$, the nodes of the three-point Gauss--Legendre rule on $[0,1]$.~Between them it is the parabola in $\mu$ through the three values, and the integral of Eq.~(\ref{eq:rew-Lsh}) is the 16-point Gauss--Legendre sum of the integrand.~The $\delta$ ``averaged over $\mu$'' of Table~\ref{tab:rew-info} is $(5\,\delta_1+8\,\delta_2+5\,\delta_3)/18$, with $\delta_{1,2,3}$ the three values.

Three checks show that the numerical errors of $\delta$ and $\Lshd$ are small against $\sigma_\delta=0.09$. For 24 Kerr draws with spins spread over $0\le a<0.95\,\Mbh$, the traced diameter agrees with that of Eq.~(\ref{eq:sh-kerr}) to $4\times10^{-4}$. For Kerr, the parabola in $\mu$ reproduces $\delta$ at other inclinations to about $10^{-3}$ for all spins up to $0.998\,\Mbh$. With 64 instead of 16 points in the integral over $\mu$, $\ln\Lshd$ changes by less than $10^{-4}$ for every draw.

\end{document}